\documentclass[journal,10pt]{IEEEtran}
\usepackage{amsmath,amssymb,amsfonts,bm}
\usepackage{amsthm}
\usepackage{algorithm}
\usepackage{algorithmic}
\usepackage{cite}
\usepackage{booktabs}
\usepackage{mathtools}
\usepackage{url}
\usepackage{microtype}
\usepackage{graphicx}
\usepackage{xcolor}
\usepackage{flafter}
\usepackage{placeins}

\usepackage{tikz}
\usetikzlibrary{positioning}

\theoremstyle{plain}

\renewcommand{\IEEEQED}{}

\newtheorem{theorem}{Theorem}
\newtheorem{proposition}{Proposition}

\newcommand{\R}{\mathbb{R}}
\newcommand{\Z}{\mathbb{Z}}
\newcommand{\1}{\mathbf{1}}
\newcommand{\0}{\mathbf{0}}
\newcommand{\I}{\mathbf{I}}
\newcommand{\E}{\mathbb{E}}
\newcommand{\tr}{\operatorname{tr}}
\newcommand{\rank}{\operatorname{rank}}

\newcommand{\argmin}{\operatorname*{arg\,min}}
\newcommand{\blkdiag}{\operatorname{blkdiag}}
\newcommand{\PEB}{\operatorname{PEB}}
\newcommand{\normw}[2]{\left\lVert #1\right\rVert_{#2}^{2}}

\title{Joint Integer Ambiguity Resolution and RIS Path Association for Carrier-Phase Positioning}

\author{Navid Najafi, Rouhollah Amiri, Mohammad Mahdi Mojahedian
\thanks{The authors are with the Department of Electrical Engineering, Sharif University of Technology, Tehran, Iran (e-mail: navid\_najafi@ee.sharif.edu, \{amiri, mojahedian\}@sharif.edu).}}

\begin{document}
\maketitle

\begin{abstract}
Carrier-phase positioning offers wavelength-scale range sensitivity, although realizing this precision requires resolving integer-cycle ambiguities. In networks assisted by reconfigurable intelligent surfaces (RISs), resolved reflected components may have unknown surface identities, coupling path association with integer ambiguity resolution. We study this problem under a calibrated Gaussian range-domain model with paired delay and phase observations and a labeled direct path. A complete cycle representation removes the integer gauge and yields an exact geometry- and association-independent phase--delay statistic. We characterize float and integer-resolved position information, establish a covariance ordering for geometry-assisted ambiguity estimation, and characterize permutation--integer phase aliases at fixed states. A finite-test permutation--integer McAulay--Seidman bound incorporates discrete alternatives under explicit unbiasedness conditions, with Cartesian products of represented local fixed-state tests proving redundant under cross-group independence. Complementary branch bounds and an exact association-conditioned affine lattice decomposition motivate a dual-tree estimator, whose nonlinear refinement is distinguished from globally certified optimization. Monte Carlo results demonstrate improved finite-budget fixing with geometry assistance and illustrate tradeoffs among wavelength, bandwidth, RIS diversity, and computational cost.
\end{abstract}


\section{Introduction}
\label{sec:intro}

\IEEEPARstart{C}{arrier-phase} positioning (CPP) offers fine range sensitivity beyond that typically available from delay measurements alone \cite{fan2022cpp,wymeersch2023globecpp}, although its periodic measurement structure makes integer-cycle ambiguity resolution essential. Reconfigurable intelligent surfaces (RISs) can improve geometric observability through additional propagation paths \cite{wymeersch2020ris,elzanaty2021bounds}. In a multi-RIS network, however, resolving reflected components may leave their originating surfaces unidentified. Since an incorrect path assignment changes the predicted propagation distance and an integer-cycle shift can compensate for part or all of the resulting phase discrepancy, reliable positioning requires understanding the coupling between both discrete uncertainties.

\subsection{Related Work}
\emph{Carrier-phase positioning and ambiguity resolution.} Integer least squares (ILS) underpins ambiguity resolution in global navigation satellite systems (GNSS), where the LAMBDA method decorrelates integer ambiguities to facilitate search \cite{teunissen1995lambda} and geometry-constrained ILS incorporates physical constraints \cite{teunissen2010compass}. Terrestrial CPP emphasizes clock synchronization and coarse timing \cite{fan2022cpp}, with CPP now incorporated into 3GPP NR Release~18 \cite{cha2025rel18}. The mixed-integer Cram\'er--Rao bound extends continuous-parameter performance analysis to uncertainty from integer ambiguities \cite{wymeersch2023globecpp}. Recent studies exploit multi-band diversity under clock imperfections \cite{shourezari2026multiband} and address collaborative CPP in asynchronous, time-varying networks \cite{jiao2025collaborative}, motivating the use of the physical delay manifold in joint cycle estimation.

\emph{RIS-assisted positioning.} Controllable reflections supplement direct links with localization information \cite{wymeersch2020ris}, as quantified through position and orientation error bounds \cite{elzanaty2021bounds} and far-field information limits \cite{emenonye2024fundamentals}. Joint localization and synchronization have been studied for SISO multicarrier signals \cite{keykhosravi2021siso}, alongside approximate maximum-likelihood estimation of channel parameters \cite{zhang2023aml}, near-field multipath models \cite{yan2025nearfield}, and joint calibration and positioning under parameter uncertainty \cite{zheng2024jrcup}. Multi-RIS architectures extend geometric coverage through receive-chain-equipped surfaces \cite{alexandropoulos2022multiris}, sidelink positioning \cite{chen2024multiris}, and learning-based synchronization \cite{fadakar2024multiris}. Related work addresses RIS-assisted multiple-object positioning \cite{shourezari2025multiobject} and hybrid near- and far-field localization with holographic MIMO \cite{cao2026hybrid}. In our setting, geometric diversity coexists with uncertainty about which surface generated each resolved reflection.

\emph{Multipath association.} Millimeter-wave positioning exploits resolved reflections for joint position and orientation estimation \cite{shahmansoori2018mmwave,mendrzik2019nlos}, while Channel-SLAM represents multipath components through virtual transmitters \cite{gentner2016slam}. Association methods include transmitter assignment \cite{ulmschneider2017association}, visibility information \cite{ulmschneider2020visibility}, and multiple-measurement association for non-ideal reflectors \cite{wielandner2023slam}. In RIS networks, semi-passive RIS-equipped users can circumvent measurement-to-user association \cite{keykhosravi2021passive}, whereas two-dimensional path classification distinguishes propagation components in near-field localization \cite{kang2025pathclassification}. Our setting introduces a distinct coupling because the paired delay and phase observations belong to resolved components whose reflected-path labels and cycle integers are both unknown, motivating the structural analysis, performance bounds, and joint estimator developed here.

\subsection{Contributions}
Under the calibrated static range-domain model, cycle reduction and delay profiling isolate complementary aspects of the discrete unknowns, while geometry helps recover information lost by differencing and finite likelihood-ratio tests account for discrete alternatives. We make the following contributions.
\begin{itemize}
\item \emph{Integer-cycle structure and ambiguity geometry.} A complete integer-quotient basis combining local and cooperative cycles yields an exact geometry- and association-independent phase--delay statistic, while the fixed-state permutation--integer phase alias characterization establishes the structural role of the labeled direct path.
\item \emph{Performance characterization.} We establish the float and integer-resolved information matrices and a positive-semidefinite covariance ordering for geometry-assisted ambiguity estimation. Our finite-test permutation--integer McAulay--Seidman bound incorporates discrete alternatives under explicit unbiasedness conditions, with Cartesian products of represented local fixed-state tests proving redundant under raw-group independence.
\item \emph{Structured joint estimation.} Complementary integer- and association-domain branch bounds and an exact association-conditioned affine ILS decomposition motivate a dual-tree estimator, which distinguishes nonlinear candidate generation and refinement from globally certified optimization.
\end{itemize}

\subsection{Outline and Notations}
Section~\ref{sec:model} introduces the system model. Section~\ref{sec:cycles} derives identifiable integer cycles and the association-independent observation. Section~\ref{sec:oracle} analyzes information and geometry-assisted ambiguity resolution. Section~\ref{sec:jointgeometry} characterizes permutation--integer ambiguity geometry. Section~\ref{sec:pimsb} develops the mixed-discrete performance bound. Section~\ref{sec:estimator} presents joint estimation. Section~\ref{sec:numerical} reports numerical results. Section~\ref{sec:conclusion} concludes the paper.

Throughout the paper, bold lowercase and uppercase letters (including bold Greek symbols) denote vectors and matrices, while scalars are unbold and expectations use braces $\E\{\cdot\}$. The sets of real numbers and integers are denoted by $\R$ and $\Z$, respectively. Transposition, Moore--Penrose pseudoinversion, trace, rank, block-diagonal assembly, and Kronecker products are denoted by $(\cdot)^{\mathsf T}$, $(\cdot)^\dagger$, $\tr(\cdot)$, $\rank(\cdot)$, $\blkdiag(\cdot)$, and $\otimes$. We denote identity, all-ones, and zero objects by $\I_n$, $\1_n$, and $\0$, use $\normw{\mathbf{x}}{\mathbf{W}}=\mathbf{x}^{\mathsf T}\mathbf{W}\mathbf{x}$ for weighted squared norms, and write $\preceq$ for the positive-semidefinite ordering.

%%%%%%%%%%%%%%%%%%%%%%%%%%%%%%%%%%%%%%%%%%%%%%%%%%%%%%%%%%%%

\section{System Model}
\label{sec:model}

\subsection{Geometry and Path Distances}

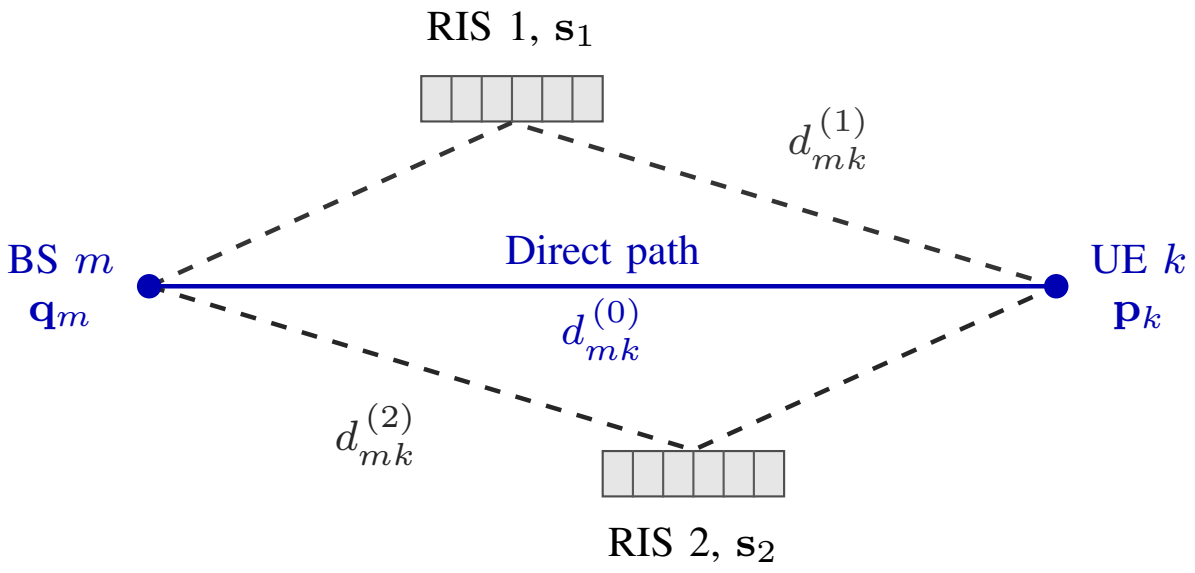
\begin{figure}[b]
\centering
\begin{tikzpicture}[
    font=\footnotesize,
    pathline/.style={line width=0.85pt},
    ris/.style={
        draw=black!70,
        fill=black!10,
        minimum width=12mm,
        minimum height=3mm,
        inner sep=0pt
    }
]

% Nodes
\coordinate (bs) at (0,0);
\coordinate (ue) at (6,0);
\node[ris] (r1) at (2.4,1.24) {};
\node[ris] (r2) at (3.6,-1.24) {};

% Direct path
\draw[pathline,blue!70!black]
    (bs) -- node[above,fill=white,inner sep=2pt]
    {Direct path} (ue);

\draw[draw=none]
    (bs) -- node[below,inner sep=2pt,blue!70!black]
    {$d_{mk}^{\,(0)}$} (ue);

% Reflected paths
\draw[pathline,white!20!black,dashed]
    (bs) -- (r1.south) -- (ue);

\draw[pathline,white!15!black,dashed]
    (bs) -- (r2.north) -- (ue);

% RIS elements
\foreach \x in {-4,-2,0,2,4}{
    \draw[black!65]
        ([xshift=\x mm]r1.south) --
        ([xshift=\x mm]r1.north);
    \draw[black!65]
        ([xshift=\x mm]r2.south) --
        ([xshift=\x mm]r2.north);
}

% BS and UE
\fill[blue!70!black] (bs) circle (2.3pt)
    node[left=3pt,align=center]
    {BS $m$\\$\mathbf{q}_m$};

\fill[blue!70!black] (ue) circle (2.3pt)
    node[right=3pt,align=center]
    {UE $k$\\$\mathbf{p}_k$};

% RIS labels
\node[above=2pt of r1]
    {RIS 1, $\mathbf{s}_1$};
\node[below=2pt of r2]
    {RIS 2, $\mathbf{s}_2$};

% Path labels
\node[above right,white!20!black]
    at (4.1,0.65) {$d_{mk}^{\,(1)}$};
\node[below left,white!15!black]
    at (1.9,-0.65) {$d_{mk}^{\,(2)}$};

\end{tikzpicture}
\caption{Direct and RIS-reflected paths for a BS--UE pair, with paired delay and carrier-phase measurements. The direct path is labeled, whereas the RIS identities of the reflected components are unknown.}
\label{fig:system}
\end{figure}

Consider a static network in $\mathbb{R}^D$, where $D\in\{2,3\}$, comprising $M\geq 1$ base stations (BSs) at known positions $\mathbf{q}_m$, $R\geq 1$ RISs at known positions $\mathbf{s}_r$, and $K\geq 1$ user equipments (UEs) at unknown positions $\mathbf{p}_k$. For BS--UE pair $(m,k)$, the direct-path and RIS-$r$ reflected distances illustrated in Fig.~\ref{fig:system} are
\begin{align}
d_{mk}^{\,(0)}(\mathbf{p}_k)&=\lVert \mathbf{p}_k-\mathbf{q}_m\rVert, \label{eq:direct_distance}\\
d_{mk}^{\,(r)}(\mathbf{p}_k)&=\lVert \mathbf{q}_m-\mathbf{s}_r\rVert+\lVert \mathbf{p}_k-\mathbf{s}_r\rVert,
\quad r=1,\ldots,R, \label{eq:ris_distance}
\end{align}
and collected in physical-path order into
\begin{equation}
\mathbf{d}_{mk}(\mathbf{p}_k)=
\begin{bmatrix}
d_{mk}^{\,(0)} & d_{mk}^{\,(1)} & \cdots & d_{mk}^{\,(R)}
\end{bmatrix}^{\mathsf T}.
\label{eq:distance_vector}
\end{equation}

% \begin{figure}[t]
% \centering
% \includegraphics[width=0.85\columnwidth]{system_model.pdf}
% \caption{One BS--UE group with a labeled direct path and two illustrative RIS paths. Delay and phase are paired within each resolved component, whereas reflected-path RIS identities are unknown.}
% \label{fig:system}
% \end{figure}

Each BS transmits a known positioning waveform, with calibrated BS timing, hardware delays, and passive RIS responses, while UE timing remains unknown. Abstracting the aperture-level behavior studied in \cite{ozdogan2020physics,ozturk2023amplitude}, we model each RIS as a known effective reflection point with calibrated phase response over the operating region.

For each BS--UE pair, we assume one labeled direct path and $R$ resolved reflections with paired delay and carrier-phase measurements, although the RIS identities remain unknown. Since overlapping paths complicate channel extraction \cite{zhou2026channel,lee2026channel}, resolvability is an explicit assumption beyond the specification of geometry or bandwidth. We also assume calibrated path-specific phase shifts, the absence of independent unknown phase offsets across paths, and an observation set free of missed or spurious paths.

Let $\Pi_R$ denote the set of $R\times R$ permutation matrices. To model the unknown path association for BS--UE pair $(m,k)$, let $\mathbf{P}_{mk}\in\Pi_R$ and define
\begin{equation}
\bar{\mathbf{P}}_{mk}=\blkdiag(1,\mathbf{P}_{mk}),
\label{eq:Pbar}
\end{equation}
which leaves the direct path fixed while permuting the $R$ reflected paths.

\subsection{Delay and Carrier-Phase Observations}

Working in the range domain after waveform processing, let $b_k$ denote the clock bias of UE $k$ in meters, and let $\beta_m$ and $\kappa_k$ denote BS and UE carrier-phase offsets in cycles. For group $(m,k)$, define the raw observed-slot integer vector
\begin{equation}
\mathbf{n}_{mk}=
\begin{bmatrix}
n_{mk}^{(0)} & n_{mk}^{(1)} & \cdots & n_{mk}^{(R)}
\end{bmatrix}^{\mathsf T}\in\Z^{R+1},
\label{eq:raw_integer}
\end{equation}
where each $j\ge1$ indexes an observed reflected slot, so permutations act on the physical path geometry while the integers retain their observed-slot indexing. The range-domain delay and carrier-phase observations are
\begin{align}
\mathbf{y}_{mk}^{\tau}
&=\bar{\mathbf{P}}_{mk}^{\mathsf T}\mathbf{d}_{mk}(\mathbf{p}_k)+b_k\1+\mathbf{w}_{mk}^{\tau},
\label{eq:delay_model}\\
\mathbf{y}_{mk}^{\phi}
&=\bar{\mathbf{P}}_{mk}^{\mathsf T}\mathbf{d}_{mk}(\mathbf{p}_k)
+\lambda \mathbf{n}_{mk}
+\lambda(\beta_m+\kappa_k)\1+\mathbf{w}_{mk}^{\phi},
\label{eq:phase_model}
\end{align}
where $\lambda$ is the carrier wavelength. The zero-mean Gaussian errors $\mathbf{w}_{mk}^{\tau}$ and $\mathbf{w}_{mk}^{\phi}$ have state-independent covariances and are mutually independent across measurement types and BS--UE groups. Each group covariance $\mathbf{R}_{t,mk}$ ($t\in\{\tau,\phi\}$) is known, positive definite, and fixed in observed-slot order independently of $\mathbf{P}_{mk}$, yielding the block-diagonal stacked covariance
\begin{equation}
\mathbf{R}_t=\blkdiag_{k,m}(\mathbf{R}_{t,mk}),\qquad t\in\{\tau,\phi\}.
\label{eq:noise_blocks}
\end{equation}
The Gaussian model approximates extracted carrier-phase measurements at sufficiently high signal quality, in contrast to the exact wrapped-phase likelihood. The real offsets $\beta_m$ and $\kappa_k$ are unrestricted, with $\kappa_k$ absorbing UE timing and oscillator phase.

Stacking groups with UE index $k$ outermost, BS index $m$ innermost, and the direct slot first yields $E=MK(R+1)$ observations per measurement type, collected into $\mathbf{p},\mathbf{b},\mathbf{d}(\mathbf{p}),\mathbf{y}^\tau,\mathbf{y}^\phi,\mathbf{n},\mathbf{w}^\tau$, and $\mathbf{w}^\phi$. The incidence matrix $\mathbf{A}_\tau\in\R^{E\times K}$ places a one in the observing UE column of each row, while $\mathbf{A}_\phi\in\R^{E\times(M+K)}$ places ones in the corresponding BS and UE columns. Because a common BS shift can be canceled by an opposite UE shift, $\rank(\mathbf{A}_\phi)=M+K-1$. Fixing $\beta_1=0$ and deleting its column produces the full-column-rank matrix $\mathbf{A}_0$ and offset vector $\bm{\alpha}\in\R^{M+K-1}$.

\subsection{Integer Gauge}

For integer vectors $\mathbf{a}\in\Z^M$ and $\mathbf{c}\in\Z^K$, with $a_1=0$ without loss of generality, the gauge transformation
\begin{align}
n_{mk}^{(j)}&\mapsto n_{mk}^{(j)}+a_m+c_k,\nonumber\\
\beta_m&\mapsto\beta_m-a_m,\qquad
\kappa_k\mapsto\kappa_k-c_k
\label{eq:integer_gauge}
\end{align}
leaves every phase observation in \eqref{eq:phase_model} invariant, so removing this gauge ambiguity leaves the following number of independent integer ambiguity combinations
\begin{equation}
N_z=MK(R+1)-(M+K-1)=MKR+(M-1)(K-1).
\label{eq:Nz}
\end{equation}
Section~\ref{sec:cycles} constructs these independent integer combinations and establishes their completeness, while global identifiability of UE positions and path associations requires separate analysis.

\subsection{Estimation Objective and Regularity}

Our objective is to jointly estimate the UE positions, clock biases, identifiable integer ambiguity combinations, and RIS path associations, assuming known wavelength, anchor geometry, noise covariances, and calibrated responses. The observation model excludes temporal tracking, angle measurements, and RIS identity codes.

Let $\bm{\theta}=[\mathbf{p}^{\mathsf T}, \mathbf{b}^{\mathsf T}]^{\mathsf T}$ collect the UE positions and clock biases, and let $\bm{\Pi}=\blkdiag_{k,m}(\bar{\mathbf{P}}_{mk})$ collect the path associations. With feasible position and clock-bias domains assumed separable across UEs, the Gaussian observation model gives the delay-only and joint estimation costs
\begin{align}
J_\tau(\bm{\theta},\bm{\Pi})
&=\normw{\mathbf{y}^\tau-\bm{\Pi}^{\mathsf T}\mathbf{d}(\mathbf{p})-\mathbf{A}_\tau\mathbf{b}}{\mathbf{R}_\tau^{-1}},\\
J_{\rm raw}(\bm{\theta},\bm{\alpha},\mathbf{n},\bm{\Pi})
&=J_\tau(\bm{\theta},\bm{\Pi})\label{eq:Jraw}\\
&\quad+\normw{\mathbf{y}^\phi-\bm{\Pi}^{\mathsf T}\mathbf{d}(\mathbf{p})-\lambda\mathbf{n}-\lambda\mathbf{A}_0\bm{\alpha}}{\mathbf{R}_\phi^{-1}}.
\nonumber
\end{align}

The joint maximum-likelihood (ML) estimator minimizes \eqref{eq:Jraw} over the continuous and discrete unknowns, with the phase offsets treated as nuisance parameters and the integer ambiguities identified up to the gauge transformation in \eqref{eq:integer_gauge}.

Throughout the paper, nonlinear profile costs are defined as infima unless their minima are attained, and certified search aims to recover any one of the global minimizers when several exist. The Fisher information and covariance analyses assume UE positions distinct from all BS and RIS locations, together with a full-column-rank delay Jacobian.

\section{Identifiable Integer Cycles and an Association-Independent Observation}
\label{sec:cycles}

\subsection{Explicit Cycle Basis}

Within each BS--UE pair, differencing the reflected-path ambiguities with respect to the direct-path ambiguity eliminates the shared phase offset, while double differencing the direct-path integers across BSs and UEs retains additional offset-invariant information, analogous to GNSS \cite{teunissen1995lambda}. We thus define $MKR$ local cycles and $(M-1)(K-1)$ cooperative cycles as
\begin{align}
u_{mkj}&=n_{mk}^{(j)}-n_{mk}^{(0)}, \qquad j=1,\ldots,R,
\label{eq:local_cycle}\\
v_{mk}&=n_{mk}^{(0)}-n_{m1}^{(0)}-n_{1k}^{(0)}+n_{11}^{(0)},
\quad m\ge2,~k\ge2,
\label{eq:coop_cycle}
\end{align}
which stack into the cycle vector
\begin{equation}
\bm{\zeta}=\begin{bmatrix}\mathbf{u}^{\mathsf T}&\mathbf{v}^{\mathsf T}\end{bmatrix}^{\mathsf T}
\in\Z^{N_z}.
\label{eq:zeta}
\end{equation}

Define the difference matrices $\mathbf{D}_{R+1}=[-\1_R\ \ \I_R]$, $\mathbf{D}_M=[-\1_{M-1}\ \ \I_{M-1}]$, and $\mathbf{D}_K=[-\1_{K-1}\ \ \I_{K-1}]$, set $\mathbf{C}_u=\I_{MK}\otimes \mathbf{D}_{R+1}$, and let $\mathbf{S}_0\in\R^{MK\times E}$ extract the direct-path integers from $\mathbf{n}$. A complete cycle matrix is
\begin{equation}
\mathbf{C}=
\begin{bmatrix}
\mathbf{C}_u\\
(\mathbf{D}_K\otimes \mathbf{D}_M)\mathbf{S}_0
\end{bmatrix}
\triangleq
\begin{bmatrix}\mathbf{C}_u\\\mathbf{C}_v\end{bmatrix},
\qquad \bm{\zeta}=\mathbf{C}\mathbf{n},
\label{eq:Cmatrix}
\end{equation}
where $\mathbf{C}_v$ follows the group stacking order of Section~\ref{sec:model} and is absent when $M=1$ or $K=1$. Conversely, for any $\bm{\zeta}\in\Z^{N_z}$, define the canonical raw representative $\mathbf{n}=\mathbf{T}\bm{\zeta}$ by
\begin{align}
n_{mk}^{(0)}&=\begin{cases}v_{mk},&m>1,\ k>1,\\0,&m=1\ \lor\ k=1,\end{cases}\nonumber\\
n_{mk}^{(j)}&=n_{mk}^{(0)}+u_{mkj},\qquad j\ge1,
\label{eq:canonical_lift}
\end{align}
which specifies an integer matrix $\mathbf{T}\in\Z^{E\times N_z}$ satisfying $\mathbf{C}\mathbf{T}=\I_{N_z}$. The following theorem establishes that the proposed cycles capture all integer ambiguity information invariant to the gauge transformation in \eqref{eq:integer_gauge}.

\begin{theorem}[Complete identifiable cycle representation]
\label{thm:complete_cycles}
The cycle matrix $\mathbf{C}$ satisfies
\begin{equation}
\mathbf{C}\mathbf{A}_\phi=\0,
\qquad
\rank(\mathbf{C})=N_z=MKR+(M-1)(K-1).
\label{eq:C_rank}
\end{equation}
The map $\mathbf{C}:\Z^E\to\Z^{N_z}$ is surjective. Moreover, two raw integer vectors $\mathbf{n},\mathbf{n}'\in\Z^E$ satisfy $\mathbf{C}\mathbf{n}=\mathbf{C}\mathbf{n}'$ if and only if their difference has the gauge form
\begin{equation}
n_{mk}^{(j)}-n_{mk}^{\prime(j)}=a_m+c_k
\label{eq:gauge_completeness}
\end{equation}
for some integer vectors $\mathbf{a}\in\Z^M$ and $\mathbf{c}\in\Z^K$, uniformly over all paths $j$ in every group $(m,k)$.
\end{theorem}

\begin{proof}
Every column of $\mathbf{A}_\phi$ is constant across the $R+1$ slots of each group $(m,k)$, representing an additive BS-plus-UE shift $a_m+c_k$. Since $\mathbf{D}_{R+1}\1_{R+1}=\0$, each row of $\mathbf{C}_u=\I_{MK}\otimes\mathbf{D}_{R+1}$ annihilates every group-constant vector, giving $\mathbf{C}_u\mathbf{A}_\phi=\0$. On the direct-path entries extracted by $\mathbf{S}_0$, each row of $\mathbf{C}_v$ evaluates $(a_m+c_k)-(a_m+c_1)-(a_1+c_k)+(a_1+c_1)=0$, which implies $\mathbf{C}_v\mathbf{A}_\phi=\0$ and hence $\mathbf{C}\mathbf{A}_\phi=\0$.

Next, let $\bm{\zeta}=[\mathbf{u}^{\mathsf T},\mathbf{v}^{\mathsf T}]^{\mathsf T}\in\Z^{N_z}$ be arbitrary and form $\mathbf{n}=\mathbf{T}\bm{\zeta}$ via \eqref{eq:canonical_lift}. Substituting \eqref{eq:canonical_lift} into \eqref{eq:local_cycle} yields $n_{mk}^{(j)}-n_{mk}^{(0)}=u_{mkj}$ for all $(m,k,j)$. When $M,K\ge2$, \eqref{eq:canonical_lift} sets $n_{m1}^{(0)}=n_{1k}^{(0)}=n_{11}^{(0)}=0$, so \eqref{eq:coop_cycle} yields $n_{mk}^{(0)}-n_{m1}^{(0)}-n_{1k}^{(0)}+n_{11}^{(0)}=v_{mk}$ for all $m,k\ge2$. Hence $\mathbf{C}\mathbf{T}=\I_{N_z}$, and the integer-valued right inverse $\mathbf{T}$ establishes surjectivity of $\mathbf{C}:\Z^E\to\Z^{N_z}$ over $\Z$ and $\rank(\mathbf{C})=N_z$ without any lattice-index assumption.

Finally, suppose $\mathbf{C}\mathbf{n}=\mathbf{C}\mathbf{n}'$ and write $\Delta n_{mk}^{(j)}=n_{mk}^{(j)}-n_{mk}^{\prime(j)}\in\Z$. Since equal local cycles give $\Delta n_{mk}^{(j)}=\Delta n_{mk}^{(0)}\triangleq g_{mk}\in\Z$ for all $j\ge1$, equal cooperative cycles for $M,K\ge2$ further imply
\begin{equation}
g_{mk}=g_{m1}+g_{1k}-g_{11},
\end{equation}
which matches \eqref{eq:gauge_completeness} upon setting $a_m=g_{m1}\in\Z$ and $c_k=g_{1k}-g_{11}\in\Z$. The same form holds directly when $M=1$ (with $a_1=0,c_k=g_{1k}$) or $K=1$ (with $a_m=g_{m1},c_1=0$), while the converse follows because both blocks of $\mathbf{C}$ annihilate any shift of the form \eqref{eq:gauge_completeness}. This proves completeness of the integer quotient.
\end{proof}

\subsection{Phase--Delay Differencing and Ambiguity Estimation}

The identifiable integers can be estimated independently of position and association by differencing paired phase and delay measurements and normalizing by the wavelength
\begin{equation}
\mathbf{x}_{mk}=\frac{\mathbf{y}_{mk}^{\phi}-\mathbf{y}_{mk}^{\tau}}{\lambda}.
\label{eq:xmk}
\end{equation}
Because delay and phase remain paired within every observed slot, both path geometry and the unknown RIS permutation cancel identically, yielding
\begin{equation}
\mathbf{x}_{mk}
=\mathbf{n}_{mk}
+\left(\beta_m+\kappa_k-\frac{b_k}{\lambda}\right)\1
+\mathbf{e}_{mk},
\label{eq:difference_model}
\end{equation}
where $\mathbf{e}_{mk}=(\mathbf{w}_{mk}^{\phi}-\mathbf{w}_{mk}^{\tau})/\lambda$. Stacking across groups gives $\mathbf{x}=\mathbf{n}+\mathbf{A}\bm{\eta}+\mathbf{e}$, where $\mathbf{A}=\mathbf{A}_0$ spans $\operatorname{col}(\mathbf{A}_\phi)$ and $\bm{\eta}\in\R^{M+K-1}$ collects the effective phase offsets after absorbing $-b_k/\lambda$. Under independent phase and delay noise, $\mathbf{e}$ has covariance $\bm{\Sigma}_x=(\mathbf{R}_\phi+\mathbf{R}_\tau)/\lambda^2$, and applying $\mathbf{C}$ yields the association-independent cycle statistic
\begin{equation}
\mathbf{r}_z=\mathbf{C}\mathbf{x}=\bm{\zeta}+\bm{\epsilon}_z,
\label{eq:rz}
\end{equation}
where $\bm{\epsilon}_z=\mathbf{C}\mathbf{e}$ is zero-mean Gaussian with covariance
\begin{equation}
\bm{\Sigma}_{\zeta}^{(q)}
=\mathbf{C}\bm{\Sigma}_x\mathbf{C}^{\mathsf T}
=\frac{1}{\lambda^2}\mathbf{C}(\mathbf{R}_\phi+\mathbf{R}_\tau)\mathbf{C}^{\mathsf T}.
\label{eq:Sigma_q}
\end{equation}
Appendix~\ref{app:profile} proves that $\mathbf{r}_z$ preserves the profiled likelihood of the difference experiment exactly,
\begin{equation}
\min_{\bm{\eta}}
\normw{\mathbf{x}-\mathbf{n}-\mathbf{A}\bm{\eta}}{\bm{\Sigma}_x^{-1}}
=
\normw{\mathbf{C}\mathbf{x}-\mathbf{C}\mathbf{n}}{(\mathbf{C}\bm{\Sigma}_x\mathbf{C}^{\mathsf T})^{-1}}.
\label{eq:profile_cycle_identity}
\end{equation}
Distinct means in \eqref{eq:rz} identify the integer quotient, whereas global joint identifiability and sufficiency for the raw model require separate analysis of the retained geometric structure.

Partitioning $\mathbf{r}_z=[\mathbf{r}_u^{\mathsf T},\mathbf{r}_v^{\mathsf T}]^{\mathsf T}$ and $\bm{\Sigma}_{\zeta}^{(q)}=\begin{bmatrix}\bm{\Sigma}_{uu}&\bm{\Sigma}_{uv}\\\bm{\Sigma}_{vu}&\bm{\Sigma}_{vv}\end{bmatrix}$ decomposes the cycle metric conditionally as
\begin{align}
J_{\rm cyc}(\mathbf{u},\mathbf{v})
&=\normw{\mathbf{r}_u-\mathbf{u}}{\bm{\Sigma}_{uu}^{-1}}
+\normw{\widetilde{\mathbf{r}}_v(\mathbf{u})-\mathbf{v}}{\bm{\Sigma}_{v|u}^{-1}},
\label{eq:conditional_cycle_metric}\\
\bm{\Sigma}_{v|u}
&=\bm{\Sigma}_{vv}-\bm{\Sigma}_{vu}\bm{\Sigma}_{uu}^{-1}\bm{\Sigma}_{uv},\\
\widetilde{\mathbf{r}}_v(\mathbf{u})
&=\mathbf{r}_v-\bm{\Sigma}_{vu}\bm{\Sigma}_{uu}^{-1}(\mathbf{r}_u-\mathbf{u}).
\end{align}
Under \eqref{eq:noise_blocks}, the local term factors across groups, but the conditional cooperative term, when present, remains essential to joint integer search. Both the metric decomposition and coordinatewise rounding alone are insufficient to guarantee the joint optimum.

\section{Oracle-Association Information and Geometry-Assisted Ambiguity Resolution}
\label{sec:oracle}

Known path associations isolate the localization gain from integer fixing and the effect of geometry on ambiguity estimation.

Using the true permutation $\bm{\Pi}_0$, we reorder the observations and covariances as $\bm{\Pi}_0\mathbf{y}^t$ and $\bm{\Pi}_0\mathbf{R}_t\bm{\Pi}_0^{\mathsf T}$ ($t\in\{\tau,\phi\}$), respectively. We likewise reorder the raw integer ambiguities, recompute their cycles using $\mathbf{C}$, and retain the original notation. The estimator in Section~\ref{sec:estimator}, in contrast, operates in observed-slot order without knowledge of the true permutation.

With the geometric Jacobian $\mathbf{G}=\partial\mathbf{d}/\partial\mathbf{p}^{\mathsf T}$, define
\begin{equation}
\mathbf{H}_D=\begin{bmatrix}\mathbf{G}&\mathbf{A}_\tau\end{bmatrix}.
\label{eq:HD}
\end{equation}
In the columns of UE $k$, each direct row contains $(\mathbf{p}_k-\mathbf{q}_m)^{\mathsf T}/d_{mk}^{(0)}$ and each reflected row contains $(\mathbf{p}_k-\mathbf{s}_r)^{\mathsf T}/\lVert\mathbf{p}_k-\mathbf{s}_r\rVert$, with zeros in all other UE columns. Because reflected rows for a given $(k,r)$ share geometry and clock entries across BSs, each UE contributes at most $M+R$ distinct rows, giving $\rank(\mathbf{H}_D)\leq K\min\{D+1,M+R\}$. Thus $M+R\geq D+1$ is necessary for full column rank, whose sufficiency depends on the propagation geometry. Assuming $\rank(\mathbf{H}_D)=K(D+1)$, the delay-only Fisher information matrix (FIM) and local covariance bound are
\begin{equation}
\mathbf{J}_D=\mathbf{H}_D^{\mathsf T}\mathbf{R}_\tau^{-1}\mathbf{H}_D,
\qquad
\bm{\Sigma}_D=\mathbf{J}_D^{-1}.
\label{eq:JD}
\end{equation}

Eliminating phase offsets via $\mathbf{C}$ produces, with $\mathbf{w}_C^\phi=\mathbf{C}\mathbf{w}^\phi$,
\begin{equation}
\mathbf{y}_C^{\phi}=\mathbf{C}\mathbf{y}^{\phi}=\mathbf{C}\mathbf{d}(\mathbf{p})+\lambda\bm{\zeta}+\mathbf{w}_C^{\phi},
\qquad
\mathbf{R}_C=\mathbf{C}\mathbf{R}_\phi \mathbf{C}^{\mathsf T},
\label{eq:cycle_phase_model}
\end{equation}
and $\mathbf{H}_C=[\mathbf{C}\mathbf{G},\ \0_{N_z\times K}]$. Let $\bm{\xi}=[\bm{\theta}^{\mathsf T},\bm{\alpha}^{\mathsf T}]^{\mathsf T}$. Profiling $\bm{\alpha}$ via Appendix~\ref{app:profile} defines the full branch objective
\begin{align}
J_{\rm full}(\bm{\theta},\bm{\zeta},\bm{\Pi})
&=\min_{\bm{\alpha}}J_{\rm raw}(\bm{\theta},\bm{\alpha},\mathbf{T}\bm{\zeta},\bm{\Pi})\label{eq:Jfull}\\
&=J_\tau(\bm{\theta},\bm{\Pi})
+\normw{\mathbf{C}[\mathbf{y}^\phi-\bm{\Pi}^{\mathsf T}\mathbf{d}(\mathbf{p})]-\lambda\bm{\zeta}}{\mathbf{R}_C^{-1}},\nonumber
\end{align}
and under oracle association,
\begin{align}
&\min_{\bm{\alpha}}
\normw{\mathbf{y}^{\phi}-\mathbf{d}(\mathbf{p})-\lambda \mathbf{n}-\lambda \mathbf{A}_0\bm{\alpha}}{\mathbf{R}_\phi^{-1}}\nonumber\\
&\qquad=\normw{\mathbf{C}[\mathbf{y}^{\phi}-\mathbf{d}(\mathbf{p})]-\lambda\bm{\zeta}}{\mathbf{R}_C^{-1}}.
\label{eq:phase_profile}
\end{align}

Following the equivalent Fisher information approach \cite{shen2010wideband}, we temporarily relax $\bm{\zeta}\in\R^{N_z}$, for which the joint FIM is
\begin{equation}
\mathbf{J}_{\theta,\zeta}=
\begin{bmatrix}
\mathbf{J}_D+\mathbf{H}_C^{\mathsf T}\mathbf{R}_C^{-1}\mathbf{H}_C & \lambda \mathbf{H}_C^{\mathsf T}\mathbf{R}_C^{-1}\\
\lambda \mathbf{R}_C^{-1}\mathbf{H}_C & \lambda^2\mathbf{R}_C^{-1}
\end{bmatrix}.
\label{eq:joint_fim}
\end{equation}

\begin{theorem}[Float--resolved information structure]
\label{thm:float_resolved}
When all identifiable carrier cycles are relaxed to $\R^{N_z}$, the equivalent information and covariance bound for $\bm{\theta}$ reduce to the delay-only values
\begin{equation}
\mathbf{J}_F=\mathbf{J}_D,
\qquad
\bm{\Sigma}_F=\bm{\Sigma}_D.
\label{eq:float_info}
\end{equation}
When the integer cycles are known, the information increases to
\begin{equation}
\mathbf{J}_R=\mathbf{J}_D+\mathbf{H}_C^{\mathsf T}\mathbf{R}_C^{-1}\mathbf{H}_C,
\qquad
\bm{\Sigma}_R=\mathbf{J}_R^{-1}\preceq\bm{\Sigma}_D.
\label{eq:resolved_info}
\end{equation}
The inverse-FIM covariance for the relaxed ambiguities (exact for the unconstrained affine Gaussian model) is
\begin{equation}
\bm{\Sigma}_{\zeta}^{\rm full}
=\frac{1}{\lambda^2}
\left[\mathbf{R}_C+\mathbf{H}_C\bm{\Sigma}_D\mathbf{H}_C^{\mathsf T}\right].
\label{eq:Sigma_full}
\end{equation}
Moreover, with $\mathbf{L}_{\zeta}=-\lambda\bm{\Sigma}_R\mathbf{H}_C^{\mathsf T}\mathbf{R}_C^{-1}$, the float and resolved covariances satisfy the exact identity
\begin{equation}
\bm{\Sigma}_D=\bm{\Sigma}_R+\mathbf{L}_{\zeta}\bm{\Sigma}_{\zeta}^{\rm full}\mathbf{L}_{\zeta}^{\mathsf T}.
\label{eq:float_resolved_identity}
\end{equation}
\end{theorem}

\begin{proof}
Partition \eqref{eq:joint_fim} as $\mathbf{J}_{\theta\theta}=\mathbf{J}_D+\mathbf{H}_C^{\mathsf T}\mathbf{R}_C^{-1}\mathbf{H}_C$, $\mathbf{J}_{\theta\zeta}=\lambda\mathbf{H}_C^{\mathsf T}\mathbf{R}_C^{-1}$, and $\mathbf{J}_{\zeta\zeta}=\lambda^2\mathbf{R}_C^{-1}$. For real-valued $\bm{\zeta}$, the equivalent FIM for $\bm{\theta}$ is the Schur complement of $\mathbf{J}_{\zeta\zeta}$, given by
\begin{align}
\mathbf{J}_F
&=\mathbf{J}_{\theta\theta}-\mathbf{J}_{\theta\zeta}\mathbf{J}_{\zeta\zeta}^{-1}\mathbf{J}_{\theta\zeta}^{\mathsf T}\nonumber\\
&=\mathbf{J}_D+\mathbf{H}_C^{\mathsf T}\mathbf{R}_C^{-1}\mathbf{H}_C
-\mathbf{H}_C^{\mathsf T}\mathbf{R}_C^{-1}\mathbf{R}_C\mathbf{R}_C^{-1}\mathbf{H}_C
=\mathbf{J}_D,
\end{align}
so $\bm{\Sigma}_F=\mathbf{J}_D^{-1}=\bm{\Sigma}_D$. For known $\bm{\zeta}$, the FIM is $\mathbf{J}_R=\mathbf{J}_{\theta\theta}\succeq\mathbf{J}_D\succ\0$, and inversion reverses the Loewner order, proving $\bm{\Sigma}_R=\mathbf{J}_R^{-1}\preceq\bm{\Sigma}_D$.

For the relaxed ambiguity covariance, the Schur complement of $\mathbf{J}_R$ in \eqref{eq:joint_fim} gives
\begin{align}
(\bm{\Sigma}_{\zeta}^{\rm full})^{-1}
&=\mathbf{J}_{\zeta\zeta}-\mathbf{J}_{\theta\zeta}^{\mathsf T}\mathbf{J}_R^{-1}\mathbf{J}_{\theta\zeta}\nonumber\\
&=\lambda^2\Big[\mathbf{R}_C^{-1}
-\mathbf{R}_C^{-1}\mathbf{H}_C\mathbf{J}_R^{-1}\mathbf{H}_C^{\mathsf T}\mathbf{R}_C^{-1}\Big].
\end{align}
Since $\mathbf{J}_R=\mathbf{J}_D+\mathbf{H}_C^{\mathsf T}\mathbf{R}_C^{-1}\mathbf{H}_C$, the Woodbury matrix identity equates the bracketed matrix to $(\mathbf{R}_C+\mathbf{H}_C\mathbf{J}_D^{-1}\mathbf{H}_C^{\mathsf T})^{-1}=(\mathbf{R}_C+\mathbf{H}_C\bm{\Sigma}_D\mathbf{H}_C^{\mathsf T})^{-1}$. Inverting both sides gives \eqref{eq:Sigma_full}. Finally, block inversion of $\mathbf{J}_{\theta,\zeta}$ gives its top-left inverse block as
\begin{equation*}
\bm{\Sigma}_D=\mathbf{J}_R^{-1}+\mathbf{J}_R^{-1}\mathbf{J}_{\theta\zeta}\bm{\Sigma}_{\zeta}^{\rm full}\mathbf{J}_{\theta\zeta}^{\mathsf T}\mathbf{J}_R^{-1}.
\end{equation*}
Substitution of $\mathbf{L}_\zeta=-\mathbf{J}_R^{-1}\mathbf{J}_{\theta\zeta}$ establishes \eqref{eq:float_resolved_identity}.
\end{proof}

These local bounds, exact in the affine Gaussian model, distinguish the localization gain of resolved cycles from the zero phase-information gain when all cycles float freely.

\begin{theorem}[Geometry-assisted ambiguity covariance]
\label{thm:geometry_gain}
The physical delay model cannot worsen the relaxed cycle-ambiguity covariance relative to the geometry-free phase--delay difference experiment,
\begin{equation}
\bm{\Sigma}_{\zeta}^{\rm full}\preceq\bm{\Sigma}_{\zeta}^{(q)},
\label{eq:geometry_order}
\end{equation}
with exact positive-semidefinite difference
\begin{equation}
\bm{\Sigma}_{\zeta}^{(q)}-\bm{\Sigma}_{\zeta}^{\rm full}
=
\frac{1}{\lambda^2}
\mathbf{C}\left[\mathbf{R}_\tau-\mathbf{H}_D\bm{\Sigma}_D\mathbf{H}_D^{\mathsf T}\right]\mathbf{C}^{\mathsf T}
\succeq\0.
\label{eq:geometry_difference}
\end{equation}
\end{theorem}

\begin{proof}
Each column of $\mathbf{A}_\tau$ matches the corresponding UE column of $\mathbf{A}_\phi$, so Theorem~\ref{thm:complete_cycles} implies $\mathbf{C}\mathbf{A}_\tau=\0$ and hence $\mathbf{C}\mathbf{H}_D=[\mathbf{C}\mathbf{G},\ \mathbf{C}\mathbf{A}_\tau]=\mathbf{H}_C$. Substituting this identity and $\mathbf{R}_C=\mathbf{C}\mathbf{R}_\phi\mathbf{C}^{\mathsf T}$ into \eqref{eq:Sigma_full} and subtracting from \eqref{eq:Sigma_q} cancels the phase-noise term, leaving the equality in \eqref{eq:geometry_difference}. To establish its sign, factor the bracketed matrix as
\begin{equation*}
\mathbf{R}_{\tau,\perp}\triangleq\mathbf{R}_\tau-\mathbf{H}_D\bm{\Sigma}_D\mathbf{H}_D^{\mathsf T}
=\mathbf{R}_\tau^{1/2}(\I_E-\mathbf{P}_D)\mathbf{R}_\tau^{1/2},
\end{equation*}
where
\begin{equation}
\mathbf{P}_D=\mathbf{R}_\tau^{-1/2}\mathbf{H}_D\bm{\Sigma}_D\mathbf{H}_D^{\mathsf T}\mathbf{R}_\tau^{-1/2}.
\end{equation}
Because $\mathbf{H}_D$ has full column rank and $\bm{\Sigma}_D=(\mathbf{H}_D^{\mathsf T}\mathbf{R}_\tau^{-1}\mathbf{H}_D)^{-1}$, direct multiplication confirms $\mathbf{P}_D^{\mathsf T}=\mathbf{P}_D$ and $\mathbf{P}_D^2=\mathbf{P}_D$. Thus $\mathbf{P}_D$ is a symmetric orthogonal projector with eigenvalues in $\{0,1\}$, which ensures $\I_E-\mathbf{P}_D\succeq\0$. Congruence by $\mathbf{C}\mathbf{R}_\tau^{1/2}$ preserves positive semidefiniteness, proving \eqref{eq:geometry_difference} and \eqref{eq:geometry_order}.
\end{proof}

Equality in \eqref{eq:geometry_order} holds if and only if $\mathbf{C}\mathbf{R}_{\tau,\perp}\mathbf{C}^{\mathsf T}=\0$. Since $\rank(\mathbf{P}_D)=K(D+1)$, $\rank(\bm{\Sigma}_{\zeta}^{(q)}-\bm{\Sigma}_{\zeta}^{\rm full})\leq\min\{N_z,E-K(D+1)\}$, so the improvement vanishes when $E=K(D+1)$ and may leave some directions unchanged otherwise. Nonlinear fixing reliability requires separate analysis.

For the untruncated oracle-association ILS rule in the affine Gaussian model, the continuous error second moment satisfies
\begin{equation}
\bm{\Sigma}_{A|P}
=\bm{\Sigma}_R+\mathbf{L}_{\zeta} \mathbf{C}_{\bm{\delta}} \mathbf{L}_{\zeta}^{\mathsf T},
\label{eq:oracle_ambiguity_benchmark}
\end{equation}
where $\bm{\delta}=\widehat{\bm{\zeta}}-\bm{\zeta}$ and $\mathbf{C}_{\bm{\delta}}=\E\{\bm{\delta}\bm{\delta}^{\mathsf T}\}$. By the normal equations, the affine fixed-integer estimator $\widehat{\bm{\theta}}_R(\bm{\zeta})$ has zero-mean error with covariance $\bm{\Sigma}_R$ that is uncorrelated with the float-ambiguity error, and joint Gaussianity establishes independence. Fixing via ILS shifts the error by $\mathbf{L}_\zeta\bm{\delta}$ with zero cross term, so the identity describes an estimator-specific second moment, distinct from a universal lower bound.

\section{Joint Permutation--Integer Ambiguity Geometry}
\label{sec:jointgeometry}

To characterize how integer shifts compensate for incorrect associations, we eliminate phase offsets with $\mathbf{C}$ and form the reduced observation vector
\begin{equation}
\mathbf{y}_R=
\begin{bmatrix}
\mathbf{y}^\tau\\\mathbf{y}_C^\phi
\end{bmatrix}
=
\bm{\mu}(\bm{\theta},\bm{\zeta},\bm{\Pi})+\mathbf{w}_R,
\label{eq:reduced_observation}
\end{equation}
with mean and noise covariance
\begin{align}
\bm{\mu}(\bm{\theta},\bm{\zeta},\bm{\Pi})&=
\begin{bmatrix}
\bm{\Pi}^{\mathsf T}\mathbf{d}(\mathbf{p})+\mathbf{A}_\tau\mathbf{b}\\
\mathbf{C}\bm{\Pi}^{\mathsf T}\mathbf{d}(\mathbf{p})+\lambda\bm{\zeta}
\end{bmatrix},
\label{eq:reduced_mean}\\
\mathbf{R}&=\blkdiag(\mathbf{R}_\tau,\mathbf{R}_C),
\label{eq:Rreduced}
\end{align}
where $\mathbf{w}_R=[(\mathbf{w}^\tau)^{\mathsf T},
(\mathbf{w}_C^\phi)^{\mathsf T}]^{\mathsf T}$. This reduced model preserves the objective in \eqref{eq:Jfull}. As in Section~\ref{sec:oracle}, we order the observations according to the true path association, such that the true permutation is represented by $\I$. Let the true solution be $(\bm{\theta}_0,\bm{\zeta}_0,\I)$ with mean $\bm{\mu}_0=\bm{\mu}(\bm{\theta}_0,\bm{\zeta}_0,\I)$.

At fixed true positions and clock biases, a competing association $\bm{\Pi}_q$ and integer shift $\bm{\delta}_q\in\Z^{N_z}$ change the path distances and observation mean by
\begin{align}
\mathbf{g}_q&=(\bm{\Pi}_q^{\mathsf T}-\I)
\mathbf{d}(\mathbf{p}_0), \label{eq:gq}\\
\bm{\Delta}_q^{(0)}&=
\begin{bmatrix}
\mathbf{g}_q\\\mathbf{C}\mathbf{g}_q+\lambda\bm{\delta}_q
\end{bmatrix}.
\label{eq:delta0}
\end{align}

\subsection{Permutation--Lattice Aliases}

We first examine when integer ambiguities can exactly compensate for an incorrect path association in the phase observations.

\begin{proposition}[Fixed-position permutation--integer alias]
\label{prop:alias}
At fixed continuous state $\bm{\theta}_0$, an incorrect association $\bm{\Pi}_q$ is indistinguishable from the true association based on phase observations alone if and only if
\begin{equation}
\mathbf{C}\mathbf{g}_q+\lambda\bm{\delta}_q=\0
\label{eq:alias_condition}
\end{equation}
for some $\bm{\delta}_q\in\Z^{N_z}$, or equivalently, $\mathbf{C}\mathbf{g}_q\in\mathcal L_z$, where $\mathcal L_z=\{\lambda\mathbf{z}:\mathbf{z}\in\Z^{N_z}\}$ is the carrier-cycle lattice.
\end{proposition}

\begin{proof}
At fixed $\bm{\theta}_0$, the reduced phase vector $\mathbf{y}_C^\phi$ under $(\bm{\theta}_0,\bm{\zeta}_0,\I)$ and under $(\bm{\theta}_0,\bm{\zeta}_0+\bm{\delta}_q,\bm{\Pi}_q)$ follows Gaussian distributions with identical positive-definite covariance $\mathbf{R}_C$, because $\mathbf{R}_\phi$ is fixed in observed-slot order independently of $\bm{\Pi}_q$. Two Gaussian distributions sharing a nonsingular covariance coincide if and only if their means agree, that is, $\mathbf{C}\bm{\Pi}_q^{\mathsf T}\mathbf{d}(\mathbf{p}_0)+\lambda(\bm{\zeta}_0+\bm{\delta}_q)=\mathbf{C}\mathbf{d}(\mathbf{p}_0)+\lambda\bm{\zeta}_0$. Rearranging gives \eqref{eq:alias_condition}, which holds for some $\bm{\delta}_q\in\Z^{N_z}$ if and only if $\mathbf{C}\mathbf{g}_q=-\lambda\bm{\delta}_q\in\mathcal L_z$.
\end{proof}

This phenomenon is a phase-only alias because the delay block still separates the branches at fixed $\bm{\theta}_0$ whenever $\mathbf{g}_q\ne\0$. Because every admissible permutation fixes the direct path,
\begin{equation}
\mathbf{C}_v(\bm{\Pi}_q^{\mathsf T}-\I)\mathbf{d}(\mathbf{p}_0)=\0,
\label{eq:cv_zero}
\end{equation}
confining exact fixed-position phase aliases to the local cycle block with $\bm{\delta}_{v,q}=\0$. Letting $\mathbf{d}_{mk}^{\rm RIS}$ collect the $R$ reflected distances of group $(m,k)$ at $\mathbf{p}_0$, the local displacement $\bm{\gamma}_{u,mk}=(\mathbf{P}_{mk}^{\mathsf T}-\I)\mathbf{d}_{mk}^{\rm RIS}$ satisfies
\begin{equation}
(\mathbf{P}_{mk}^{\mathsf T}-\I)\mathbf{d}_{mk}^{\rm RIS}+\lambda\bm{\delta}_{u,mk}=\0.
\label{eq:local_alias}
\end{equation}
Every permutation cycle in $\mathbf{P}_{mk}$ can therefore permute only RIS distances congruent modulo $\lambda$. For $L$ distinct modulo-$\lambda$ residue classes of sizes $n_1,\ldots,n_L$, exactly $\prod_{\ell=1}^{L}n_\ell!$ permutations (including the identity) admit a unique compensating integer shift. The count applies exclusively to phase-only aliases, since the joint delay--phase model retains the delay constraints.

In the canonical $M=K=1$, $R=2$ case with $\gamma=d^{(2)}-d^{(1)}$, the labeled direct anchor gives swap displacement $[\gamma,-\gamma]^{\mathsf T}$, so exact phase aliases occur when
\begin{equation}
\gamma/\lambda\in\Z.
\label{eq:direct_anchor_alias}
\end{equation}
Without the direct anchor, when only the reflected-path difference is identifiable, the swap displacement is $-2\gamma$, and the spacing between successive phase aliases is halved according to the condition
\begin{equation}
2\gamma/\lambda\in\Z.
\label{eq:ris_only_alias}
\end{equation}
The periodicity of these aliases is jointly governed by the carrier wavelength and the structure of the identifiable cycle graph. We quantify fixed-state proximity to the lattice and joint separation through
\begin{align}
A_\phi^2(\bm{\Pi}_q)
&=\min_{\bm{\delta}\in\Z^{N_z}}
\normw{\mathbf{C}\mathbf{g}_q+\lambda\bm{\delta}}{\mathbf{R}_C^{-1}},
\label{eq:phase_alias_metric}\\
D_{\rm fix}^2(\bm{\Pi}_q)
&=\normw{\mathbf{g}_q}{\mathbf{R}_\tau^{-1}}+A_\phi^2(\bm{\Pi}_q).
\label{eq:Dfix}
\end{align}

\subsection{Nonlocal Joint Competitors}

For a wrong branch $q=(\bm{\Pi}_q,\bm{\delta}_q)$ with mean $\bm{\mu}_q(\bm{\theta})=\bm{\mu}(\bm{\theta},\bm{\zeta}_0+\bm{\delta}_q,\bm{\Pi}_q)$, allowing the continuous state to vary gives the following pseudo-true state and nonlocal separation, assuming attainment
\begin{align}
\bm{\theta}_q^\star
&\in\argmin_{\bm{\theta}}
\normw{\bm{\mu}_q(\bm{\theta})-\bm{\mu}_0}{\mathbf{R}^{-1}},
\label{eq:pseudotrue}\\
D_q^2
&=\normw{\bm{\mu}_q(\bm{\theta}_q^\star)-\bm{\mu}_0}{\mathbf{R}^{-1}},
\label{eq:Dq}
\end{align}
with position shift $\mathbf{v}_q=\mathbf{p}_q^\star-\mathbf{p}_0$. The pair $(D_q,\lVert\mathbf{v}_q\rVert)$ separates \emph{detectability} from \emph{severity}, especially when small $D_q$ accompanies a large displacement. With nonunique minimizers, $D_q$ is invariant while $\mathbf{v}_q$ depends on the chosen minimizer.

To construct candidate test alternatives around the reference state, we linearize the wrong branch at $\mathbf{p}_0$ using the tangent Jacobian
\begin{equation}
\mathbf{D}_q=\begin{bmatrix}
\bm{\Pi}_q^{\mathsf T}\mathbf{G}&\mathbf{A}_\tau\\
\mathbf{C}\bm{\Pi}_q^{\mathsf T}\mathbf{G}&\0
\end{bmatrix},
\end{equation}
yielding the minimum-norm unconstrained tangent shift and residual tangent distance
\begin{align}
\bm{\nu}_q^{\rm lin}
&=-\mathbf{J}_q^\dagger \mathbf{h}_q,
\qquad
\mathbf{J}_q=\mathbf{D}_q^{\mathsf T}\mathbf{R}^{-1}\mathbf{D}_q,
\label{eq:tangent_nu}\\
D_{q,\rm lin}^2
&=(\bm{\Delta}_q^{(0)})^{\mathsf T}\mathbf{R}^{-1}\bm{\Delta}_q^{(0)}
-\mathbf{h}_q^{\mathsf T}\mathbf{J}_q^\dagger \mathbf{h}_q,
\label{eq:tangent_distance}
\end{align}
where $\mathbf{h}_q=\mathbf{D}_q^{\mathsf T}\mathbf{R}^{-1}\bm{\Delta}_q^{(0)}$. The unconstrained tangent distance provides a local approximation, with nonlinear feasibility and certified lower bounds requiring separate justification.

\section{Permutation--Integer McAulay--Seidman Bound}
\label{sec:pimsb}

To account for discrete jumps absent from the local CRB, we augment the continuous score with finitely many centered likelihood ratios \cite{mcaulay1969,medina2021}. The finite-test bound applies to the stated unbiased estimator class, with scope distinct from arbitrary biased estimation and the global Barankin bound.

\subsection{Raw Likelihood and Unbiasedness Conditions}
We use the raw observations to exploit the independence of measurements across BS--UE pairs, since the cooperative cycles in the reduced model generally introduce cross-group correlations.

Under the canonical lift \eqref{eq:canonical_lift} and phase gauge $\beta_1=0$, let $\bm{\vartheta}=(\bm{\xi},\bm{\zeta},\bm{\Pi})$. The raw observation $\mathbf{y}=[(\mathbf{y}^\tau)^{\mathsf T},(\mathbf{y}^\phi)^{\mathsf T}]^{\mathsf T}$ has covariance $\mathbf{R}_0=\blkdiag(\mathbf{R}_\tau,\mathbf{R}_\phi)$ and mean
\begin{equation}
\mathbf{m}(\bm{\vartheta})=
\begin{bmatrix}
\bm{\Pi}^{\mathsf T}\mathbf{d}(\mathbf{p})+\mathbf{A}_\tau\mathbf{b}\\
\bm{\Pi}^{\mathsf T}\mathbf{d}(\mathbf{p})+\lambda\mathbf{T}\bm{\zeta}+\lambda\mathbf{A}_0\bm{\alpha}
\end{bmatrix}.
\label{eq:raw_bound_mean}
\end{equation}
Using the reference ordering ($\bm{\Pi}_0=\I$) with reference state $\bm{\vartheta}_0$ and mean $\mathbf{m}_0=\mathbf{m}(\bm{\vartheta}_0)$, let $\mathbf{S}_p$ extract $\mathbf{p}$ from $\bm{\xi}$, and define $\mathbf{D}_0=\partial\mathbf{m}/\partial\bm{\xi}^{\mathsf T}$, $\mathbf{s}_0=\mathbf{D}_0^{\mathsf T}\mathbf{R}_0^{-1}(\mathbf{y}-\mathbf{m}_0)$, and $\mathbf{J}_0=\mathbf{D}_0^{\mathsf T}\mathbf{R}_0^{-1}\mathbf{D}_0$ at $\bm{\vartheta}_0$.

For $Q$ feasible alternatives $\bm{\vartheta}_q$ ($q=1,\ldots,Q$), set $\bm{\Delta}^{\rm raw}_q=\mathbf{m}(\bm{\vartheta}_q)-\mathbf{m}_0$, $\mathbf{v}_q=\mathbf{p}_q-\mathbf{p}_0$, $L_q=f(\mathbf{y};\bm{\vartheta}_q)/f(\mathbf{y};\bm{\vartheta}_0)$, and $\phi_q=L_q-1$, where $f$ is the Gaussian density. Assume $\widehat{\mathbf{p}}$ has finite second moment at $\bm{\vartheta}_0$, is unbiased at $\bm{\vartheta}_0$ and every $\bm{\vartheta}_q$, and is locally unbiased in all continuous directions at the interior point $\bm{\vartheta}_0$. The local Gaussian likelihood ratios are differentiable in $L^2$ under the reference law along continuous-state perturbations, so the finite second moment permits differentiation of the estimator expectation by Cauchy--Schwarz. Changing measure to each specified alternative supplies the other moment constraint. Thus, for $\mathbf{e}=\widehat{\mathbf{p}}-\mathbf{p}_0$,
\begin{equation}
\E_0\{\mathbf{e}\mathbf{s}_0^{\mathsf T}\}=\mathbf{S}_p,
\qquad
\E_0\{\mathbf{e}\phi_q\}=\mathbf{v}_q.
\label{eq:bound_moments}
\end{equation}
The bound applies to ILS-fixed or budget-limited nonlinear estimators only if \eqref{eq:bound_moments} holds.

Under the reference law, $\mathbf{r}_0=\mathbf{y}-\mathbf{m}_0$ is zero-mean Gaussian with covariance $\mathbf{R}_0$. The common-covariance likelihood ratio satisfies
\begin{equation*}
\log L_q=(\bm{\Delta}^{\rm raw}_q)^{\mathsf T}\mathbf{R}_0^{-1}\mathbf{r}_0-\tfrac12\normw{\bm{\Delta}^{\rm raw}_q}{\mathbf{R}_0^{-1}}.
\end{equation*}
The Gaussian moment-generating function and its first derivative give $\E_0\{L_q\}=1$ and $\E_0\{\mathbf{r}_0L_q\}=\bm{\Delta}^{\rm raw}_q$. Applying the same function to the sum of two likelihood-ratio exponents cancels the individual quadratic terms, leaving $\E_0\{L_qL_r\}=\exp((\bm{\Delta}^{\rm raw}_q)^{\mathsf T}\mathbf{R}_0^{-1}\bm{\Delta}^{\rm raw}_r)$. Consequently,
\begin{align}
\mathbf{h}_q&=\E_0\{\mathbf{s}_0\phi_q\}
=\mathbf{D}_0^{\mathsf T}\mathbf{R}_0^{-1}\bm{\Delta}^{\rm raw}_q,
\label{eq:hq_pimsb}\\
[\mathbf{K}_{\rm LR}]_{qr}&=\E_0\{\phi_q\phi_r\}
=\exp\big((\bm{\Delta}^{\rm raw}_q)^{\mathsf T}\mathbf{R}_0^{-1}\bm{\Delta}^{\rm raw}_r\big)-1.
\label{eq:Rqr}
\end{align}
With $\mathbf{H}=[\mathbf{h}_1,\ldots,\mathbf{h}_Q]$ and $\mathbf{V}=[\mathbf{v}_1,\ldots,\mathbf{v}_Q]$, assemble
\begin{equation}
\mathbf{J}_Q=\begin{bmatrix}\mathbf{J}_0&\mathbf{H}\\\mathbf{H}^{\mathsf T}&\mathbf{K}_{\rm LR}\end{bmatrix},
\qquad
\mathbf{A}_Q=\begin{bmatrix}\mathbf{S}_p&\mathbf{V}\end{bmatrix}.
\end{equation}
Under range compatibility
\begin{equation}
\mathbf{A}_Q=\mathbf{A}_Q\mathbf{J}_Q^\dagger\mathbf{J}_Q,
\label{eq:bound_compatibility}
\end{equation}
the finite-test bound is
\begin{equation}
\E_0\{\mathbf{e}\mathbf{e}^{\mathsf T}\}\succeq
\mathbf{B}_{\rm PI}(Q)=\mathbf{A}_Q\mathbf{J}_Q^\dagger\mathbf{A}_Q^{\mathsf T}.
\label{eq:pimsb}
\end{equation}
Indeed, for $\mathbf{f}_Q=[\mathbf{s}_0^{\mathsf T},\phi_1,\ldots,\phi_Q]^{\mathsf T}$, we have $\E_0\{\mathbf{f}_Q\mathbf{f}_Q^{\mathsf T}\}=\mathbf{J}_Q$ and $\E_0\{\mathbf{e}\mathbf{f}_Q^{\mathsf T}\}=\mathbf{A}_Q$. For any $\mathbf{h}\in\ker(\mathbf{J}_Q)$, $\E_0\{(\mathbf{h}^{\mathsf T}\mathbf{f}_Q)^2\}=0$, so $\mathbf{h}^{\mathsf T}\mathbf{f}_Q=0$ almost surely and $\mathbf{A}_Q\mathbf{h}=0$. This proves necessity of \eqref{eq:bound_compatibility}, under which the residual $\mathbf{e}-\mathbf{A}_Q\mathbf{J}_Q^\dagger\mathbf{f}_Q$ has positive-semidefinite second moment equal to $\E_0\{\mathbf{e}\mathbf{e}^{\mathsf T}\}-\mathbf{A}_Q\mathbf{J}_Q^\dagger\mathbf{A}_Q^{\mathsf T}$. If \eqref{eq:bound_compatibility} fails, no finite-second-moment estimator satisfies \eqref{eq:bound_moments}, and a pseudoinverse cannot repair that incompatibility.

\subsection{Local Mixed-Discrete Reduction}
In the canonical gauge,
\begin{equation}
n_{m1}^{(0)}=0,\qquad n_{1k}^{(0)}=0,
\label{eq:gauge_fix_bound}
\end{equation}
so each raw group $g=(m,k)$ carries its permutation, local cycles, and (when $m,k>1$) cooperative direct integer. At fixed $\bm{\xi}$, these discrete coordinates form a product of independent raw-group experiments while shared $\bm{\xi}$ preserves conditional independence and score additivity.

\begin{theorem}[Fixed-state cross-group mixed-discrete reduction]
\label{thm:cross_group_reduction}
For each raw group, choose a finite library of local discrete states containing the reference, and include every centered likelihood ratio perturbing exactly one group to a library state. Under \eqref{eq:noise_blocks}, appending any Cartesian-product combination of these local states at the same continuous state leaves the finite-test position bound unchanged whenever moment constraints are compatible. The same holds for $L^2$-closed local likelihood-ratio spans when the required projections and moment constraints exist.
\end{theorem}

\begin{proof}
Under \eqref{eq:noise_blocks}, raw group observations $\mathbf{y}_g$ are mutually independent at fixed $\bm{\xi}_0$, so the density factors as $f(\mathbf{y};\bm{\vartheta})=\prod_g f_g(\mathbf{y}_g;\bm{\vartheta}_g)$. A simultaneous alternative on a group subset $\mathcal S$ therefore satisfies $L_{\mathcal S}=\prod_{g\in\mathcal S}(1+\phi_g)$, giving
\begin{equation}
L_{\mathcal S}-1
=\underbrace{\sum_{g\in\mathcal S}\phi_g}_{\phi_{\mathcal S}^{(1)}}+
\underbrace{\sum_{\substack{T\subseteq\mathcal S\\|T|\ge2}}\prod_{g\in T}\phi_g}_{r_{\mathcal S}}.
\label{eq:lr_product_expansion}
\end{equation}
Each $\phi_g$ is centered with $\E_0\{\phi_g\}=0$. For any $T\subseteq\mathcal S$ with $|T|\ge2$ and any single group $g'$, choose $h\in T\setminus\{g'\}$. By cross-group independence,
\begin{equation}
\E_0\!\left\{\phi_{g'}\prod_{g\in T}\phi_g\right\}
=\E_0\{\phi_h\}\,\E_0\!\left\{\phi_{g'}\prod_{g\in T\setminus\{h\}}\phi_g\right\}=0.
\end{equation}
Similarly, because the log-likelihood is additive across groups despite shared $\bm{\xi}$, the score decomposes as $\mathbf{s}_0=\sum_{g'}\mathbf{s}_{0,g'}$, where $\mathbf{s}_{0,g'}=\nabla_{\bm{\xi}}\ln f_{g'}(\mathbf{y}_{g'};\bm{\xi}_0)$ depends solely on $\mathbf{y}_{g'}$. The same factorization gives $\E_0\{\mathbf{s}_{0,g'}\prod_{g\in T}\phi_g\}=\0$, and summing over $g'$ yields $\E_0\{\mathbf{s}_0 r_{\mathcal S}\}=\0$.

Thus $r_{\mathcal S}$ is orthogonal to the original score-and-local-feature space, and $\phi_{\mathcal S}^{(1)}$ lies in that space. Because both the product alternative and each local alternative leave the position unchanged, the prescribed error correlation of $r_{\mathcal S}$ is zero. The original minimum-second-moment projection $\mathbf{A}_Q\mathbf{J}_Q^\dagger\mathbf{f}_Q$ therefore satisfies every added moment constraint simultaneously, without increasing its second moment. Enlarging the library cannot reduce the bound, while this feasible projection attains its original value, proving equality. The argument extends to closed local spans by continuity of inner products and orthogonal projection under the stated existence conditions.
\end{proof}

Theorem~\ref{thm:cross_group_reduction} requires every support-one factor of a product to be represented, so truncation excludes unrepresented integers. Adding nonlocal continuous-state tests can introduce correlations with interaction products and thereby break the redundancy.

For a finite local library with covariance $\mathbf{K}_L$ and score correlation $\mathbf{H}_L$, residualizing $\mathbf{s}_0$ gives $\mathbf{J}_{\rm eq}^{\rm LPI}=\mathbf{J}_0-\mathbf{H}_L\mathbf{K}_L^\dagger\mathbf{H}_L^{\mathsf T}$. When $\mathbf{S}_p$ annihilates $\ker(\mathbf{J}_{\rm eq}^{\rm LPI})$,
\begin{equation}
\mathbf{B}_{\rm LPI}=\mathbf{S}_p(\mathbf{J}_{\rm eq}^{\rm LPI})^\dagger\mathbf{S}_p^{\mathsf T},
\label{eq:BLPI}
\end{equation}
and otherwise the unbiased position constraints are incompatible.

\subsection{Nonlocal Discrete Competitors}
Write $\mathbf{B}_Q=\mathbf{B}_{\rm PI}(Q)$. For a new feasible test $\phi_q$ with $\mathbf{k}_q=\E_0\{\mathbf{f}_Q\phi_q\}$, define $s_q=\E_0\{\phi_q^2\}-\mathbf{k}_q^{\mathsf T}\mathbf{J}_Q^\dagger\mathbf{k}_q$ and $\mathbf{d}_q=\mathbf{v}_q-\mathbf{A}_Q\mathbf{J}_Q^\dagger\mathbf{k}_q$. The residual feature $\phi_q-\mathbf{k}_q^{\mathsf T}\mathbf{J}_Q^\dagger\mathbf{f}_Q$ is orthogonal to the previous feature span, with variance $s_q$ and prescribed error correlation $\mathbf{d}_q$. For $s_q>0$, projection onto this residual yields
\begin{equation}
\mathbf{B}_{Q+1}=\mathbf{B}_Q+\frac{\mathbf{d}_q\mathbf{d}_q^{\mathsf T}}{s_q}\succeq\mathbf{B}_Q.
\label{eq:rank_one_update}
\end{equation}
If $s_q=0$, then $\mathbf{d}_q=\0$ indicates redundancy whereas $\mathbf{d}_q\ne\0$ indicates incompatibility. Greedy enlargement is therefore monotone on compatible additions. Pseudo-true branches from Section~\ref{sec:jointgeometry} generate nonlocal candidates. For $(\bm{\theta}_q,\bm{\zeta}_0+\bm{\delta}_q,\bm{\Pi}_q)$, set $\mathbf{h}_q^\phi=\bm{\Pi}_q^{\mathsf T}\mathbf{d}(\mathbf{p}_q)-\mathbf{d}(\mathbf{p}_0)+\lambda\mathbf{T}\bm{\delta}_q$. Minimizing raw phase separation gives
\begin{equation*}
\Delta\bm{\alpha}_q^\star=-\frac{1}{\lambda}
(\mathbf{A}_0^{\mathsf T}\mathbf{R}_\phi^{-1}\mathbf{A}_0)^{-1}
\mathbf{A}_0^{\mathsf T}\mathbf{R}_\phi^{-1}\mathbf{h}_q^\phi,
\end{equation*}
so $\bm{\alpha}_q=\bm{\alpha}_0+\Delta\bm{\alpha}_q^\star$ equates raw and reduced squared phase separations by Appendix~\ref{app:profile}, although maximizing $\mathbf{B}_{\rm PI}$ may require a different choice. Valid tests use the exact mean in \eqref{eq:raw_bound_mean}, since tangent distances alone are insufficient to define likelihood ratios.

Let $\mathbf{B}_R=\mathbf{S}_p\mathbf{J}_0^{-1}\mathbf{S}_p^{\mathsf T}$, which coincides with the position block of $\bm{\Sigma}_R$ after profiling phase offsets. Nested compatible libraries obey
\begin{equation}
\mathbf{B}_R\preceq\mathbf{B}_{\rm LPI}\preceq
\mathbf{B}_{\rm LPI+Z}\preceq\mathbf{B}_{\rm PI},
\label{eq:bound_hierarchy}
\end{equation}
where $\mathbf{B}_{\rm LPI+Z}$ adds correct-association nonlocal integer--position tests and $\mathbf{B}_{\rm PI}$ further adds association-changing tests. For a full position covariance or a per-UE block, define \(\PEB(\mathbf{B})=\sqrt{\tr(\mathbf{B})}\).

\section{Structured Joint Association--Integer Estimation}
\label{sec:estimator}

Complementary delay and phase--delay reductions restrict the association and integer search spaces, while geometry supplies integer candidates for each retained association before joint nonlinear refinement.

\subsection{Two Complementary Reduced Experiments}

Two complementary reductions isolate $\bm{\zeta}$ and $\bm{\Pi}$. The phase--delay difference yields the geometry- and association-independent cycle metric
\begin{equation}
J_{\rm cyc}(\bm{\zeta})
=\normw{\mathbf{r}_z-\bm{\zeta}}{(\bm{\Sigma}_{\zeta}^{(q)})^{-1}},
\label{eq:Jcyc_est}
\end{equation}
whereas the integer-free delay likelihood yields
\begin{equation}
J_D^\star(\bm{\Pi})=\inf_{\bm{\theta}}J_\tau(\bm{\theta},\bm{\Pi}).
\label{eq:JDstar}
\end{equation}

\begin{theorem}[Dual nuisance-free branch bounds]
\label{thm:dual_bounds}
Every feasible complete branch satisfies
\begin{equation}
J_{\rm full}(\bm{\theta},\bm{\zeta},\bm{\Pi})
\ge J_{\rm cyc}(\bm{\zeta}),
\qquad
J_{\rm full}(\bm{\theta},\bm{\zeta},\bm{\Pi})
\ge J_D^\star(\bm{\Pi}),
\label{eq:dual_bounds}
\end{equation}
and consequently
\begin{equation}
J_{\rm full}(\bm{\theta},\bm{\zeta},\bm{\Pi})
\ge\max\{J_{\rm cyc}(\bm{\zeta}),J_D^\star(\bm{\Pi})\}.
\label{eq:max_dual_bound}
\end{equation}
\end{theorem}

\begin{proof}
With $\mathbf{n}=\mathbf{T}\bm{\zeta}$, define $\mathbf{e}_\tau=\mathbf{y}^\tau-\bm{\Pi}^{\mathsf T}\mathbf{d}(\mathbf{p})-\mathbf{A}_\tau\mathbf{b}$, $\mathbf{e}_\phi=\mathbf{y}^\phi-\bm{\Pi}^{\mathsf T}\mathbf{d}(\mathbf{p})-\lambda\mathbf{n}-\lambda\mathbf{A}_0\bm{\alpha}$, and $\bm{\delta}_e=\mathbf{e}_\phi-\mathbf{e}_\tau$. Setting $\mathbf{W}=\mathbf{R}_\tau^{-1}+\mathbf{R}_\phi^{-1}\succ\0$ and completing the square in $\mathbf{e}_\tau$ after substituting $\mathbf{e}_\phi=\mathbf{e}_\tau+\bm{\delta}_e$ gives
\begin{align}
&\normw{\mathbf{e}_\tau}{\mathbf{R}_\tau^{-1}}+\normw{\mathbf{e}_\phi}{\mathbf{R}_\phi^{-1}}
=\normw{\mathbf{e}_\tau+\mathbf{W}^{-1}\mathbf{R}_\phi^{-1}\bm{\delta}_e}{\mathbf{W}}\nonumber\\
&\qquad+\bm{\delta}_e^{\mathsf T}\!\left(\mathbf{R}_\phi^{-1}-\mathbf{R}_\phi^{-1}\mathbf{W}^{-1}\mathbf{R}_\phi^{-1}\right)\bm{\delta}_e.
\end{align}
By the Woodbury identity, $\mathbf{R}_\phi^{-1}-\mathbf{R}_\phi^{-1}\mathbf{W}^{-1}\mathbf{R}_\phi^{-1}=(\mathbf{R}_\phi+\mathbf{R}_\tau)^{-1}$, so dropping the nonnegative first term yields
\begin{equation}
J_{\rm raw}(\bm{\theta},\bm{\alpha},\mathbf{T}\bm{\zeta},\bm{\Pi})
\ge\normw{\mathbf{e}_\phi-\mathbf{e}_\tau}{(\mathbf{R}_\phi+\mathbf{R}_\tau)^{-1}}.
\end{equation}
Since $\mathbf{e}_\phi-\mathbf{e}_\tau=\mathbf{y}^\phi-\mathbf{y}^\tau-\lambda\mathbf{n}-\lambda\mathbf{A}_0\bm{\alpha}+\mathbf{A}_\tau\mathbf{b}$ and $\operatorname{col}(\mathbf{A}_\tau)\subseteq\operatorname{col}(\mathbf{A}_\phi)=\operatorname{col}(\mathbf{A}_0)$, there exists $\bm{\eta}\in\R^{M+K-1}$ such that $\mathbf{e}_\phi-\mathbf{e}_\tau=\lambda(\mathbf{x}-\mathbf{n}-\mathbf{A}_0\bm{\eta})$. Minimizing over all $\bm{\eta}$ and applying \eqref{eq:profile_cycle_identity} with $\bm{\Sigma}_x=(\mathbf{R}_\phi+\mathbf{R}_\tau)/\lambda^2$ and $\mathbf{C}\mathbf{n}=\bm{\zeta}$ gives $J_{\rm raw}\ge J_{\rm cyc}(\bm{\zeta})$ for every $\bm{\alpha}$, and thus $J_{\rm full}\ge J_{\rm cyc}(\bm{\zeta})$.

For the second bound, since $\mathbf{R}_C\succ\0$, dropping the nonnegative phase term in \eqref{eq:Jfull} and taking the infimum over $\bm{\theta}$ yields $J_{\rm full}\ge J_\tau(\bm{\theta},\bm{\Pi})\ge J_D^\star(\bm{\Pi})$. Combining both inequalities proves \eqref{eq:max_dual_bound}.
\end{proof}

Although shared measurements generally preclude summing the bounds, their maximum is admissible. The inequalities $J_{\rm cyc}(\bm{\zeta})\ge J_{\rm best}$ and $J_D^\star(\bm{\Pi})\ge J_{\rm best}$ prune the respective branches across the other discrete variable, with strict inequalities required to retain tied optima.

\subsection{UE-Wise Delay-Association Factorization}

Let $\bm{\Pi}_k=\{\mathbf{P}_{1k},\ldots,\mathbf{P}_{Mk}\}$. Under \eqref{eq:noise_blocks} and a product continuous domain, $(\mathbf{p}_k,b_k)$ enters only the delay measurements of UE $k$, yielding
\begin{align}
J_D^\star(\bm{\Pi})
&=\sum_{k=1}^{K}J_{D,k}^\star(\bm{\Pi}_k),
\label{eq:ue_factorization}\\
J_{D,k}^\star(\bm{\Pi}_k)
&=\inf_{\mathbf{p}_k,b_k}
\sum_{m=1}^{M}J_{mk}^{\tau}(\mathbf{p}_k,b_k,\mathbf{P}_{mk}),
\label{eq:uek_cost}
\end{align}
where $J_{mk}^\tau$ is the group-$(m,k)$ contribution to $J_\tau$. Merging $K$ UE searches over at most $(R!)^M$ states in nondecreasing delay cost orders candidates, yet cooperative phase cycles couple the UEs and the worst-case cardinality remains $(R!)^{MK}$. A truncated merge is heuristic unless valid bounds exclude every omitted state.

For a partial BS subset $\mathcal S$, the partial delay profile
\begin{equation}
J_{D,k,\mathcal S}^\star
=\inf_{\mathbf{p}_k,b_k}
\sum_{m\in\mathcal S}J_{mk}^{\tau}
\label{eq:partial_association_bound}
\end{equation}
satisfies $J_{D,k}^\star(\bm{\Pi}_k)\ge J_{D,k,\mathcal S}^\star$ and grows monotonically as BSs are added. Globally solved profiles or certified relaxations support pruning, while locally optimized costs guide ordering.

\subsection{Association-Conditioned Lattice Decomposition}

For a retained $\bm{\Pi}$, suppose an interior stationary delay fit $\widehat{\bm{\theta}}_D(\bm{\Pi})=[\widehat{\mathbf{p}}_D^{\mathsf T},\widehat{\mathbf{b}}_D^{\mathsf T}]^{\mathsf T}$ satisfies
\begin{equation}
\mathbf{H}_{D,\bm{\Pi}}^{\mathsf T}\mathbf{R}_\tau^{-1}
\big[\mathbf{y}^\tau-\bm{\Pi}^{\mathsf T}\mathbf{d}(\widehat{\mathbf{p}}_D)-\mathbf{A}_\tau\widehat{\mathbf{b}}_D\big]=\0,
\end{equation}
where $\mathbf{H}_{D,\bm{\Pi}}=[\bm{\Pi}^{\mathsf T}\mathbf{G},\mathbf{A}_\tau]$ (assumed full column rank) and $\mathbf{H}_{C,\bm{\Pi}}=[\mathbf{C}\bm{\Pi}^{\mathsf T}\mathbf{G},\0]$ are evaluated at $\widehat{\mathbf{p}}_D$. For its fixed affine surrogate, define $\bm{\Sigma}_{D,\bm{\Pi}}=(\mathbf{H}_{D,\bm{\Pi}}^{\mathsf T}\mathbf{R}_\tau^{-1}\mathbf{H}_{D,\bm{\Pi}})^{-1}$, the float ambiguity estimate
\begin{equation}
\widehat{\bm{\zeta}}_F(\bm{\Pi})
=\frac{1}{\lambda}
\left[\mathbf{y}_C^\phi-\mathbf{C}\bm{\Pi}^{\mathsf T}\mathbf{d}(\widehat{\mathbf{p}}_D(\bm{\Pi}))\right],
\label{eq:zhatF}
\end{equation}
and the fixed-linearization affine covariance
\begin{equation}
\bm{\Sigma}_{\zeta,\bm{\Pi}}^{\rm full}
=\frac{1}{\lambda^2}
\left[\mathbf{R}_C+\mathbf{H}_{C,\bm{\Pi}}\bm{\Sigma}_{D,\bm{\Pi}}\mathbf{H}_{C,\bm{\Pi}}^{\mathsf T}\right].
\label{eq:Sigma_branch}
\end{equation}

\begin{theorem}[Exact local-linear association-conditioned lattice decomposition]
\label{thm:assoc_conditioned_lattice}
Fix the branch-specific affine surrogate of the stationary delay fit above (Appendix~\ref{app:lattice}), with positive-definite noise covariances, full-column-rank $\mathbf{H}_{D,\bm{\Pi}}$, and unconstrained continuous increment in $\R^{K(D+1)}$. Letting $J_{\rm aff}^\star$ and $J_{D,\rm aff}^\star$ denote its joint continuous-profile and delay-profile values, we have
\begin{equation}
J_{\rm aff}^\star(\bm{\zeta},\bm{\Pi})
=J_{D,\rm aff}^\star(\bm{\Pi})
+\normw{\widehat{\bm{\zeta}}_F(\bm{\Pi})-\bm{\zeta}}{(\bm{\Sigma}_{\zeta,\bm{\Pi}}^{\rm full})^{-1}}.
\label{eq:exact_profile_decomp}
\end{equation}
Consequently,
\begin{equation}
\widehat{\bm{\zeta}}(\bm{\Pi})
\in\argmin_{\mathbf{z}\in\Z^{N_z}}
\normw{\widehat{\bm{\zeta}}_F(\bm{\Pi})-\mathbf{z}}{(\bm{\Sigma}_{\zeta,\bm{\Pi}}^{\rm full})^{-1}},
\label{eq:conditional_ils}
\end{equation}
and a minimum-cost association over the specified affine family satisfies
\begin{equation}
\widehat{\bm{\Pi}}_{\rm aff}
\in\argmin_{\bm{\Pi}}\left[J_{D,\rm aff}^\star(\bm{\Pi})+d_{\Z}^2(\bm{\Pi})\right],
\label{eq:joint_ml_assoc}
\end{equation}
where $d_{\Z}^2(\bm{\Pi})=\min_{\mathbf{z}\in\Z^{N_z}}\normw{\widehat{\bm{\zeta}}_F(\bm{\Pi})-\mathbf{z}}{(\bm{\Sigma}_{\zeta,\bm{\Pi}}^{\rm full})^{-1}}$.
\end{theorem}

\begin{proof}
For fixed $\bm{\Pi}$, expanding the delay term around its unconstrained minimizer eliminates the cross term via the delay normal equation. Minimizing over the continuous increment and applying the Woodbury identity (derived step by step in Appendix~\ref{app:lattice}) yields \eqref{eq:exact_profile_decomp} with center \eqref{eq:zhatF} and covariance \eqref{eq:Sigma_branch}. Restricting $\bm{\zeta}$ to $\Z^{N_z}$ produces the conditional ILS problem \eqref{eq:conditional_ils}, which is amenable to LAMBDA and MLAMBDA solvers \cite{teunissen1995lambda,chang2005mlambda}, and minimizing across $\bm{\Pi}$ establishes \eqref{eq:joint_ml_assoc}.
\end{proof}

At an interior stationary delay fit, the unconstrained affine delay minimum equals the expansion-point cost, which may differ from the global nonlinear minimum. The joint ML interpretation of \eqref{eq:joint_ml_assoc} applies only to fixed affine Gaussian branches with common covariance. Data-dependent linearizations may yield distinct surrogate and sampling covariances, while domain bounds preserve the profile only for feasible unconstrained minimizers. The nonlinear optimum may therefore select a different integer.

Because $\mathbf{C}\mathbf{A}_\tau=\0$, \eqref{eq:zhatF} admits the equivalent form
\begin{equation}
\widehat{\bm{\zeta}}_F(\bm{\Pi})
=\mathbf{r}_z+
\frac{1}{\lambda}\mathbf{C}\left[\mathbf{y}^\tau-\bm{\Pi}^{\mathsf T}\mathbf{d}(\widehat{\mathbf{p}}_D(\bm{\Pi}))\right],
\label{eq:zF_relation}
\end{equation}
which expresses the geometry gain in Theorem~\ref{thm:geometry_gain} as a cycle-projected delay-fit correction that suppresses perturbations inconsistent with the position--clock manifold.

\subsection{Dual-Tree Estimator}

\begin{algorithm}[t]
\caption{Proposed Dual-Tree Joint PI-CPP Search}
\label{alg:dual_tree}
\begin{algorithmic}[1]
\REQUIRE Search domains, noise covariances, and optional search budgets.
\STATE Compute $\mathbf{r}_z$, $\bm{\Sigma}_{\zeta}^{(q)}$, and a feasible initial branch with nonlinear cost $J_{\rm best}$.
\STATE Build per-UE delay-association lists or trees using certified delay lower bounds for pruning and local delay fits for ordering.
\STATE Merge UE states by delay score, retaining in certification mode every state whose exclusion remains unproved by a valid lower bound.
\FOR{each retained complete association $\bm{\Pi}$}
\STATE Prune only if a valid lower bound on $J_D^\star(\bm{\Pi})$ is at least $J_{\rm best}$.
\STATE Build an affine surrogate and generate an ILS candidate list via \eqref{eq:conditional_ils}.
\STATE Refine retained integer--association candidates in the nonlinear objective and update $J_{\rm best}$.
\ENDFOR
\STATE Enumerate cycle-domain integers with $J_{\rm cyc}<J_{\rm best}$ using partial-node bounds to seed additional branches, covering in certification mode every remaining pair whose exclusion remains unproved by a valid bound.
\STATE Return the incumbent, explored-state counts, and termination status, declaring certification only if every branch is globally solved or excluded by a valid bound at $J_{\rm best}$.
\end{algorithmic}
\end{algorithm}

For an integer-tree node fixing coordinate subset $I$, relaxing $I^c$ to reals yields the valid bound
\begin{equation}
\underline J_{\rm cyc}(I)=
\inf_{\mathbf{z}_{I^c}\in\R^{|I^c|}}J_{\rm cyc}(\mathbf{z}_I,\mathbf{z}_{I^c}).
\label{eq:partial_integer_bound}
\end{equation}
Because $\bm{\Sigma}_{\zeta}^{(q)}\succ0$, the incumbent ellipsoid $\{J_{\rm cyc}<J_{\rm best}\}$ contains finitely many integers, and the finite association set permits exhaustive discrete coverage in principle. One globally solved ILS per association suffices for a fixed affine family, whereas nonlinear search uses affine ILS for candidates and local refinement for feasible upper bounds. Global certification requires globally solved continuous profiles or valid lower bounds and complete discrete accounting, including every unexcluded association. Budget termination returns a heuristic incumbent, with exponential worst-case search and neither a general runtime-improvement guarantee nor a polynomial complexity guarantee.

\section{Numerical Results}
\label{sec:numerical}

\begin{figure}[!t]
	\centering
	\includegraphics[width=0.63\columnwidth]{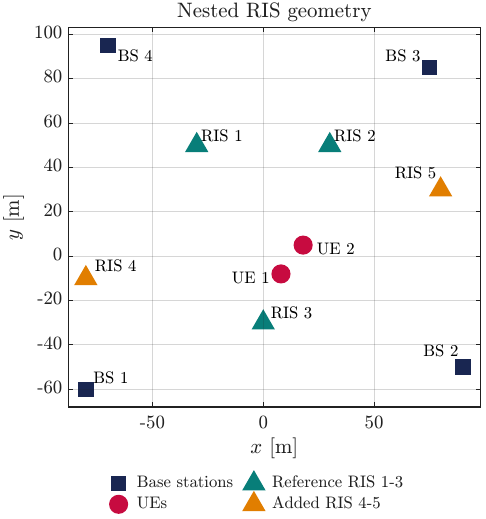}
	\caption{Nested simulation geometry, whose nominal layout comprises BSs B1--B4, UEs U1--U2, and RISs R1--R3. The diversity sweep adds surfaces while preserving existing nodes.}
	\label{fig:nested_geometry}
\end{figure}

Success rates, unconditional RMSE, and performance bounds jointly reveal how bandwidth, carrier wavelength, and RIS diversity affect branch-recovery reliability and positioning accuracy.

\begin{figure*}[!t]
\centering
\begin{minipage}[t]{0.49\textwidth}
\centering
\includegraphics[width=\linewidth]{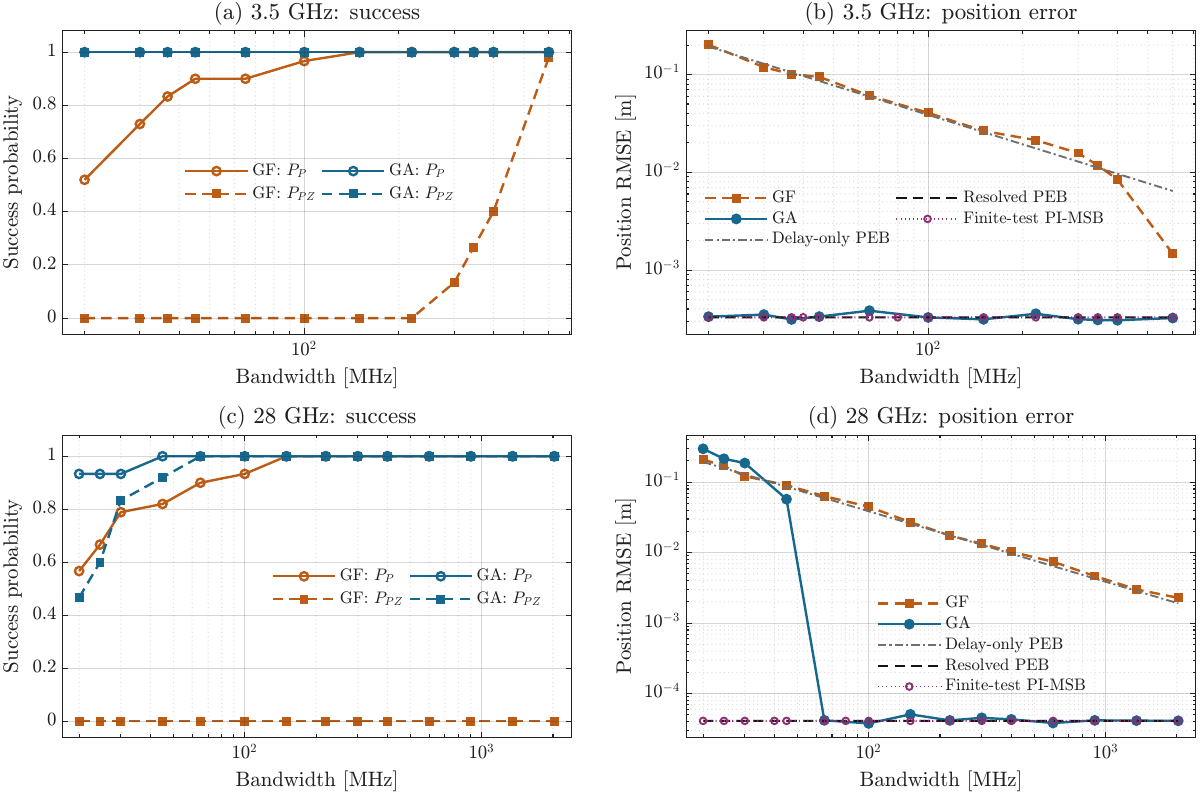}
	\caption{Bandwidth dependence of association success $P_P$ and joint success $P_{PZ}$ (left panels), together with unconditional RMSE and per-UE PEBs (right panels), at 25~dB SNR. Each cell contains 20--100 trials, and open circles denote finite-test PI-MSB evaluations.}
	\label{fig:bandwidth_sweep}
\end{minipage}\hfill
\begin{minipage}[t]{0.49\textwidth}
\centering
\includegraphics[width=\linewidth]{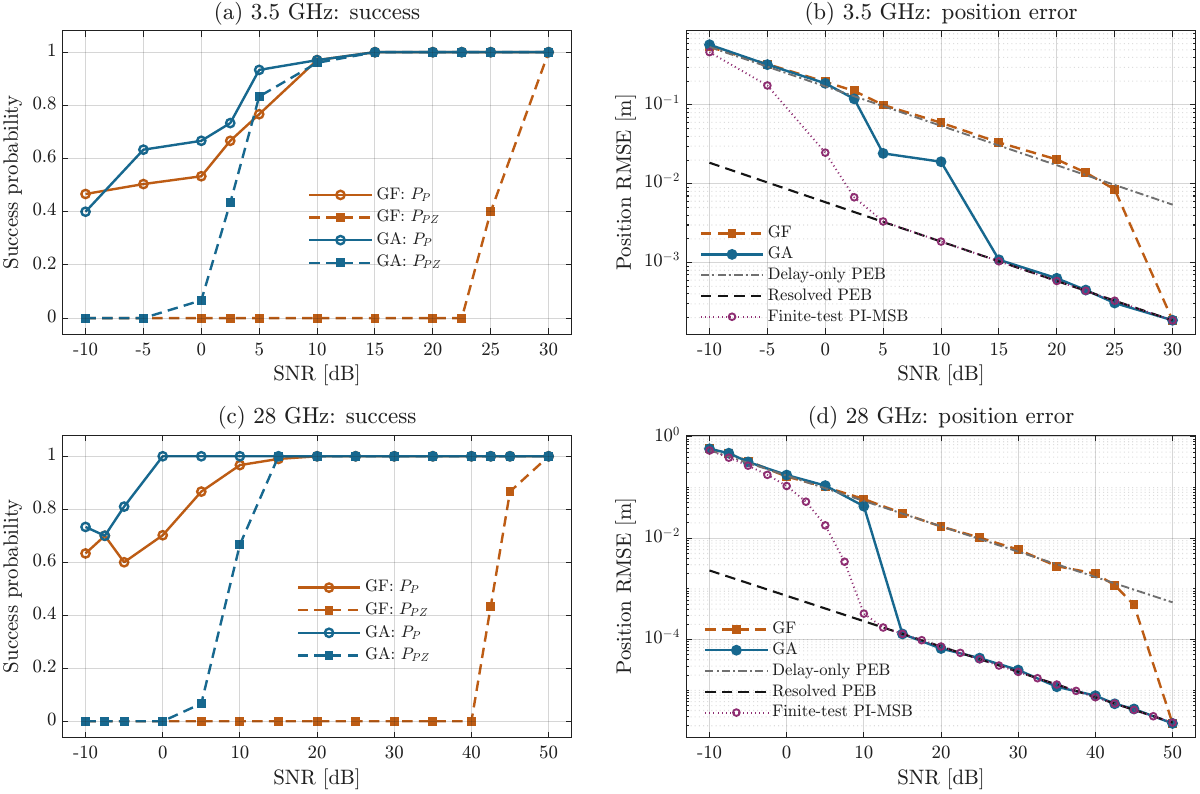}
	\caption{SNR dependence of $P_P$ and $P_{PZ}$ (left panels), together with unconditional RMSE and per-UE PEBs (right panels), at $B=400$~MHz. Each cell contains 20--100 trials, and open circles denote finite-test PI-MSB evaluations.}
	\label{fig:snr_sweep}
\end{minipage}
\end{figure*}

\subsection{Simulation Setup and Scoring}
Algorithm~\ref{alg:dual_tree} is evaluated in the calibrated 2-D layout of Fig.~\ref{fig:nested_geometry}, with four BSs at $(-80,-60)$, $(90,-50)$, $(75,85)$, and $(-70,95)$~m, two UEs at $(8,-8)$ and $(18,5)$~m, and three nominal RISs at $(-30,50)$, $(30,50)$, and $(0,-30)$~m. The diversity sweep adds RIS~4 at $(-80,-10)$~m and RIS~5 at $(80,30)$~m while preserving the original nodes. Each added surface introduces another UE-to-RIS range direction, whereas observations from additional BSs through the same RIS provide redundancy along that direction.

Each BS--UE group contains a labeled direct path and $R$ paired reflections, with independent Gaussian measurement errors having covariances $\bm{R}_\tau=\sigma_\tau^2\I_E$ and $\bm{R}_\phi=\sigma_\phi^2\I_E$. Their variances are given by
\begin{equation*}
\sigma_\tau^2=\frac{3c^2}{2\pi^2 B^2\rho},
\qquad
\sigma_\phi^2=\frac{\lambda^2}{8\pi^2\rho},
\end{equation*}
where $c$ is the speed of light, $\rho$ is linear energy SNR, and $B$ is rectangular occupied bandwidth, with the delay scaling following~\cite{shen2010wideband}.
While the geometry-free (GF) receiver generates integer candidates from $\bm{r}_z$, the geometry-assisted (GA) receiver uses $\widehat{\bm{\zeta}}_F(\bm{\Pi})$ and $\bm{\Sigma}_{\zeta,\bm{\Pi}}^{\rm full}$, with both receivers sharing association search and nonlinear refinement. The fractions $P_P$, $P_Z$, and $P_{PZ}$ denote correct association, correct observed-slot cycles, and their joint recovery, respectively, so $P_P-P_{PZ}$ measures the fraction of trials with correct labels and incorrect cycles. For $N$ trials, the unconditional RMSE is $\{(NK)^{-1}\sum_i\sum_k\|\widehat{\bm{p}}_{ik}-\bm{p}_k^\star\|^2\}^{1/2}$ and, when both subsets are nonempty, it satisfies
\begin{equation*}
\mathrm{RMSE}^2=P_{PZ}\mathrm{RMSE}_{\rm ok}^2
+(1-P_{PZ})\mathrm{RMSE}_{\rm err}^2.
\end{equation*}

All bounds use the per-UE normalization $\PEB(\cdot)/\sqrt K$. The delay-only PEB characterizes the oracle-association float experiment, whereas the resolved PEB assumes known association and cycles, and finite-test PI-MSB includes the specified discrete alternatives under~\eqref{eq:bound_moments}. Phase-assisted RMSE may lie below the delay-only PEB, and the unverified unbiasedness conditions for the finite-budget receivers make comparisons with PI-MSB diagnostic. A truth-initialized nonlinear WLS check at 28~GHz used 10,000 trials at each of 26 settings, with known association and, in the resolved case, known cycles. Its RMSE lies within 0.37\% and 0.14\% of the respective PEBs, supporting the predicted continuous-estimation scale while leaving joint branch recovery outside the scope of this check.

For PI-MSB, each carrier uses 364 local alternatives formed from nearest canonical integers and single-coordinate neighbors under each local permutation. Lattice reduction and Babai neighbors seed the nonlocal integer and association alternatives, with range-difference intersections added at 28~GHz. We profile phase offsets analytically and restrict nonlocal refinement to a diagnostic box of $\pm5$~m per position and clock coordinate, distinct from the receiver domain. After retaining the closest representative per branch at 20~MHz, the library includes up to 48 nearest branches per class at 10, 20, 40, 65, 100, and 400~MHz, and up to 64 at 28~GHz, yielding 163 integer and 159 association-changing tests. The bounds use exact Gaussian mean differences and log-domain moments of normalized, centered likelihood ratios, with compatibility and PSD ordering checked at all 116 settings across 15 carriers.

\subsection{Bandwidth Dependence}
As increasing $B$ reduces delay uncertainty while leaving the phase-noise variance unchanged, Fig.~\ref{fig:bandwidth_sweep} illustrates how the delay observations constrain competing branches whose phase discrepancies can otherwise be partly compensated through integer shifts and position displacements. GA further suppresses delay perturbations inconsistent with a common position--clock state through~\eqref{eq:zF_relation}, explaining the covariance gain in Theorem~\ref{thm:geometry_gain} while nonlinear fixing reliability remains a separate question.

At 3.5~GHz, GA recovers every sampled branch from 20~MHz onward, whereas GF has no joint successes through 220~MHz and reaches $0.98$ only at 600~MHz. At 28~GHz and 20~MHz, GA achieves $P_P=0.93$ and $P_{PZ}=0.47$, compared with $0.57$ and zero for GF, so a substantial fraction of GA trials have correct labels but incorrect cycles. Even at 400~MHz, GF correctly associates all 20 trials yet obtains no joint fixes, with zero observed joint fixes also at 2.025~GHz. In contrast, GA reaches $P_{PZ}=0.92$ at 45~MHz and succeeds in every sampled trial at 65~MHz.

The delay-only PEB decreases as $B^{-1}$, whereas the phase-dominated resolved PEB remains nearly constant. The sharp drop in GA's RMSE from 45 to 65~MHz thus primarily reflects branch recovery, with comparatively little change in local precision. At 20~MHz, GA's remaining wrong solutions are more displaced, yielding larger RMSE despite higher success than GF, which stays near the delay-only scale until fixing. Although the selected finite-test PI-MSB nearly overlaps the resolved PEB at 25~dB, the larger empirical RMSE in the ambiguity-limited regime illustrates the limits of this benchmark for finite-budget estimation. Limited test coverage, candidate truncation, nonlinear refinement, and estimator bias may contribute to this gap.

\begin{figure*}[!t]
\centering
\begin{minipage}[t]{0.48\textwidth}
\centering
\includegraphics[width=0.72\linewidth]{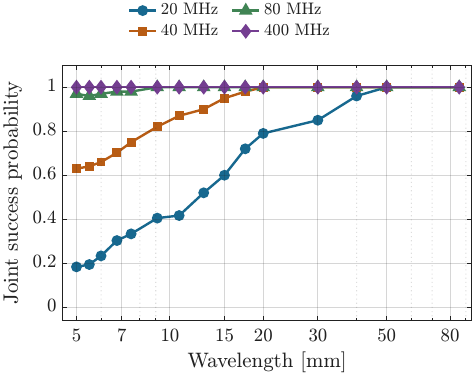}
	\caption{GA joint success $P_{PZ}$ as a function of wavelength for four bandwidths at 25~dB, with 15--100 trials per cell.}
	\label{fig:wavelength_success}
\end{minipage}\hfill
\begin{minipage}[t]{0.48\textwidth}
\centering
\includegraphics[width=0.72\linewidth]{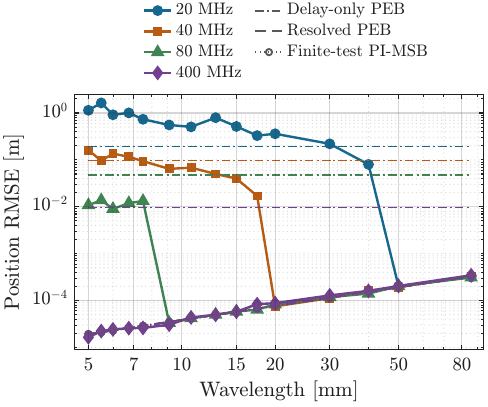}
	\caption{Unconditional position RMSE of the GA estimator versus wavelength at $25$~dB SNR for four bandwidths, together with the corresponding per-UE performance bounds.}
	\label{fig:wavelength_rmse}
\end{minipage}
\end{figure*}

\subsection{SNR Dependence}
Unlike an increase in bandwidth, an increase in SNR reduces both observation covariances, so the local PEBs in Fig.~\ref{fig:snr_sweep} scale as $\rho^{-1/2}$. Through the exponential likelihood-ratio moments in~\eqref{eq:Rqr}, PI-MSB also depends on the separation of competing means. At 28~GHz, its PEB falls from 107.27 to 17.96~mm between 0 and 5~dB, compared with 0.731 to 0.411~mm for the resolved PEB. Nonlocal integer--position alternatives account for most of this excess, which becomes negligible by 15~dB for the selected library.

At 28~GHz and 0~dB, GA associates all 30 trials correctly yet recovers no complete integer vector, before its joint success rises from $0.067$ at 5~dB to $0.667$ at 10~dB and 100/100 at 15~dB. At 3.5~GHz, GA already reaches $0.96$ at 10~dB, whereas the GF transition at 28~GHz occurs at 42.5--50~dB. Consistent with this change in recovery reliability, GA's RMSE at 28~GHz drops from $4.3\times10^{-2}$ to $1.3\times10^{-4}$~m between 10 and 15~dB, far faster than the local $\rho^{-1/2}$ scaling. This behavior primarily reflects reliable branch recovery under the assumed extracted-observation Gaussian model, including at low SNR, while global optimality and statistical efficiency require separate assessment.

\subsection{Wavelength--Bandwidth Tradeoff}
Figs.~\ref{fig:wavelength_success} and~\ref{fig:wavelength_rmse} show four of the nine tested bandwidths at 25~dB. With $f_c=c/\lambda$, the noise laws imply
\begin{equation*}
\frac{\sigma_\tau}{\lambda}=\sqrt{\frac{3}{2\pi^2\rho}}\frac{f_c}{B},
\qquad
\frac{\sigma_\phi}{\lambda}=\frac{1}{\sqrt{8\pi^2\rho}}.
\end{equation*}
Although a shorter wavelength improves phase precision in meters, phase noise in cycles remains unchanged and delay uncertainty spans more cycles, an effect that wider bandwidth mitigates. At $\lambda\simeq5$~mm, $P_{PZ}$ is $0.183$ at 20~MHz, $0.97$ at 80~MHz, and $1.00$ in 20 trials at 400~MHz. Global recovery also depends on the path-distance residues modulo $\lambda$, as characterized by the aliases in Section~\ref{sec:jointgeometry}.

At 20~MHz, increasing the carrier from 3.5 to 28 and 60~GHz reduces conditional RMSE from 0.319 to 0.041 and 0.019~mm, close to resolved PEBs of 0.329, 0.0411, and 0.0192~mm. Meanwhile, joint fixes fall from 60/60 to 25/60 and 11/60, and unconditional RMSE rises from 0.319~mm to 0.506 and 1.142~m. Even the $0.97$ success fraction at 80~MHz and approximately 5~mm leaves RMSE above the resolved scale because a few displaced solutions dominate squared error. Once recovery becomes sufficiently reliable at 400~MHz, the RMSE follows the resolved trend across the sampled wavelengths.

Across the evaluated wavelength settings, PI-MSB differs from the resolved PEB by at most 0.55\%, an increment that reflects the selected tests and leaves the broader effect of ambiguity unresolved. Since conditional RMSE selects only correctly recovered trials, its proximity to the resolved PEB provides a comparison of within-branch accuracy, with statistical efficiency requiring separate assessment. Carrier selection must therefore account for recovery probability and wrong-branch errors alongside the resolved bound.

\begin{figure*}[!t]
	\centering
	\includegraphics[width=0.66\textwidth]{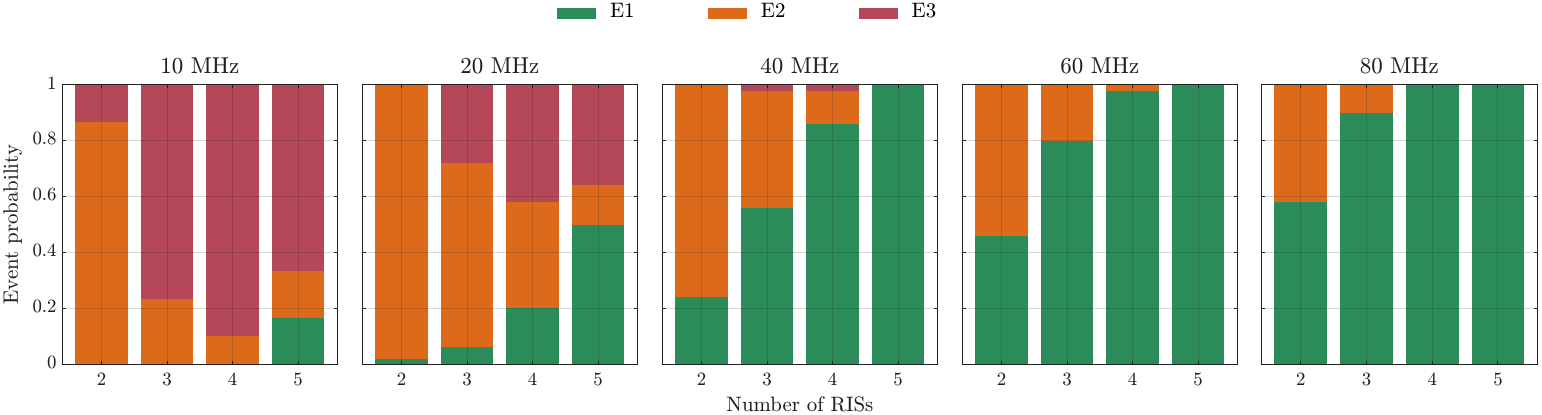}
	\caption{Branch composition at 28~GHz and 20~dB per-path SNR, distinguishing joint success ($E_1$), correct association with wrong integers ($E_2$), and wrong association ($E_3$), for $N=30$ trials at 10~MHz and $N=50$ otherwise.}
	\label{fig:ris_branches_28}
\end{figure*}

\subsection{RIS Diversity and Computational Cost}
The nested layouts in Fig.~\ref{fig:nested_geometry} are tested at 20~dB per path with $R\in\{2,3,4,5\}$, carriers of 3.5 and 28~GHz, and $B\in\{10,20,40,60,80\}$~MHz. The 40 cells contain 1680 trials, with $N=50$ in 24 cells and $N=30$ in 16, while the $E_1$, $E_2$, and $E_3$ fractions in Fig.~\ref{fig:ris_branches_28} are $P_{PZ}$, $P_P-P_{PZ}$, and $1-P_P$, respectively.

At 40--80~MHz, adding RISs mainly converts integer errors into joint success, with few observed association errors, and at 28~GHz and 40~MHz, $P_{PZ}$ increases from $0.24$ at $R=2$ to $1.00$ at $R=5$. The error composition changes at 10~MHz, where integer errors dominate for $R=2$ and association errors dominate for $R=3,4,5$. While each added surface contributes another geometric constraint, it also adds labels and cycles to recover, with $N_z=8R+3$ growing from 19 to 43 and the association space growing as $(R!)^8$. This interplay can offset the practical benefits of additional observations under a finite search budget, although the shift in failure mode remains distinct from a loss of fundamental information.

At 3.5~GHz and 10~MHz, joint success rises from $0.30$ to $0.90$ between two and five RISs, while RMSE remains near 1.2~m for $R=2,3,4$ before falling to 0.48~m at $R=5$. At 28~GHz and 40~MHz, RMSE falls from 0.27~m to $4.9\times10^{-5}$~m. These gains accompany increases in mean runtime from 17.1 to 2323~s and from 19 to 523~s, respectively.

\section{Conclusion}
\label{sec:conclusion}

Paired delay and carrier-phase observations provide complementary means of resolving the joint permutation--integer ambiguity. Although the cycle quotient isolates integers independently of geometry and association, the physical delay manifold improves float ambiguity covariance and supplies association information. Phase aliases and the finite-test permutation--integer McAulay--Seidman bound characterize discrete alternatives beyond local analysis, while branch bounds and affine profiling structure the dual-tree search and distinguish heuristic refinement from global certification. Under the calibrated post-resolution model, numerical results illustrate the benefit of geometry assistance for finite-budget fixing, the influence of nonlocal alternatives on the bound at low SNR, and the tradeoffs among wavelength, bandwidth, RIS diversity, and computational cost.

\appendices

\section{Cycle Profile Identity}
\label{app:profile}
Let $\mathbf{r}=\mathbf{x}-\mathbf{n}$ and $\bm{\Sigma}\succ\0$. Because $\mathbf{C}\mathbf{A}=\0$ (Theorem~\ref{thm:complete_cycles}), $\rank(\mathbf{C})=N_z=E-(M+K-1)$, and $\rank(\mathbf{A})=M+K-1$, the rank--nullity theorem yields $\ker(\mathbf{C})=\operatorname{col}(\mathbf{A})$ over $\R$. Thus $\mathbf{t}=\mathbf{r}-\mathbf{A}\bm{\eta}$ for some $\bm{\eta}\in\R^{M+K-1}$ if and only if $\mathbf{C}\mathbf{t}=\mathbf{C}\mathbf{r}$, transforming profiling into the strictly convex program
\begin{equation}
\min_{\mathbf{t}\in\R^E}\;\mathbf{t}^{\mathsf T}\bm{\Sigma}^{-1}\mathbf{t}
\qquad\text{s.t.}\qquad
\mathbf{C}\mathbf{t}=\mathbf{C}\mathbf{r}.
\end{equation}
Form the Lagrangian $\mathcal L(\mathbf{t},\bm{\mu})=\mathbf{t}^{\mathsf T}\bm{\Sigma}^{-1}\mathbf{t}+2\bm{\mu}^{\mathsf T}(\mathbf{C}\mathbf{t}-\mathbf{C}\mathbf{r})$, whose stationarity condition $\nabla_{\mathbf{t}}\mathcal L=2\bm{\Sigma}^{-1}\mathbf{t}^\star+2\mathbf{C}^{\mathsf T}\bm{\mu}=\0$ gives $\mathbf{t}^\star=-\bm{\Sigma}\mathbf{C}^{\mathsf T}\bm{\mu}$. Imposing $\mathbf{C}\mathbf{t}^\star=\mathbf{C}\mathbf{r}$ yields $-\mathbf{C}\bm{\Sigma}\mathbf{C}^{\mathsf T}\bm{\mu}=\mathbf{C}\mathbf{r}$. Since $\mathbf{C}$ has full row rank and $\bm{\Sigma}\succ\0$, $\mathbf{C}\bm{\Sigma}\mathbf{C}^{\mathsf T}\succ\0$ is invertible, giving $\bm{\mu}=-(\mathbf{C}\bm{\Sigma}\mathbf{C}^{\mathsf T})^{-1}\mathbf{C}\mathbf{r}$ and the unique minimizer
\begin{equation}
\mathbf{t}^\star=\bm{\Sigma}\mathbf{C}^{\mathsf T}
(\mathbf{C}\bm{\Sigma}\mathbf{C}^{\mathsf T})^{-1}\mathbf{C}\mathbf{r}.
\end{equation}
Substituting $\mathbf{t}^\star$ into the objective gives
\begin{align}
\inf_{\bm{\eta}}\normw{\mathbf{r}-\mathbf{A}\bm{\eta}}{\bm{\Sigma}^{-1}}
&=(\mathbf{t}^\star)^{\mathsf T}\bm{\Sigma}^{-1}\mathbf{t}^\star\nonumber\\
&=(\mathbf{C}\mathbf{r})^{\mathsf T}(\mathbf{C}\bm{\Sigma}\mathbf{C}^{\mathsf T})^{-1}\mathbf{C}\mathbf{r}\nonumber\\
&=\normw{\mathbf{C}\mathbf{r}}{(\mathbf{C}\bm{\Sigma}\mathbf{C}^{\mathsf T})^{-1}},
\end{align}
proving \eqref{eq:profile_cycle_identity} (with $\bm{\Sigma}=\bm{\Sigma}_x$) and \eqref{eq:phase_profile} (with $\mathbf{r}=\mathbf{y}^\phi-\mathbf{d}(\mathbf{p})-\lambda\mathbf{n}$ and $\bm{\Sigma}=\mathbf{R}_\phi$). Although the nullspace relation establishes the equivalence of feasible sets, equality of quadratic forms also requires the weighted minimization.

\section{Affine Association-Conditioned Lattice Profile}
\label{app:lattice}
For fixed $\bm{\Pi}$, consider the branch-specific affine surrogate
\begin{align}
\mathbf{y}^\tau&=\mathbf{a}_{\bm{\Pi}}+\mathbf{H}_{D,\bm{\Pi}}\bm{\nu}+\mathbf{w}_\tau,\\
\mathbf{y}_C^\phi&=\mathbf{c}_{\bm{\Pi}}+\mathbf{H}_{C,\bm{\Pi}}\bm{\nu}+\lambda\bm{\zeta}+\mathbf{w}_C,
\end{align}
with fixed intercepts $\mathbf{a}_{\bm{\Pi}},\mathbf{c}_{\bm{\Pi}}$ and unconstrained increment $\bm{\nu}\in\R^{K(D+1)}$. Suppressing $\bm{\Pi}$, let $\widehat{\bm{\nu}}_D$ minimize the delay cost with minimum $J_{D,\rm aff}^\star$ and residual $\mathbf{r}_D=\mathbf{y}^\tau-\mathbf{a}-\mathbf{H}_D\widehat{\bm{\nu}}_D$. By the normal equation $\mathbf{H}_D^{\mathsf T}\mathbf{R}_\tau^{-1}\mathbf{r}_D=\0$, setting $\bm{\nu}=\widehat{\bm{\nu}}_D+\mathbf{t}$ eliminates the cross term, giving
\begin{equation}
\normw{\mathbf{r}_D-\mathbf{H}_D\mathbf{t}}{\mathbf{R}_\tau^{-1}}
=J_{D,\rm aff}^\star+\mathbf{t}^{\mathsf T}\bm{\Sigma}_D^{-1}\mathbf{t},
\end{equation}
where $\bm{\Sigma}_D^{-1}=\mathbf{H}_D^{\mathsf T}\mathbf{R}_\tau^{-1}\mathbf{H}_D$. With $\mathbf{e}=\mathbf{y}_C^\phi-\mathbf{c}-\mathbf{H}_C\widehat{\bm{\nu}}_D-\lambda\bm{\zeta}$, the joint affine cost is strictly convex in $\mathbf{t}$ and equals
\begin{equation}
J_{\rm aff}(\widehat{\bm{\nu}}_D+\mathbf{t},\bm{\zeta})
=J_{D,\rm aff}^\star+\mathbf{t}^{\mathsf T}\bm{\Sigma}_D^{-1}\mathbf{t}
+\normw{\mathbf{e}-\mathbf{H}_C\mathbf{t}}{\mathbf{R}_C^{-1}}.
\end{equation}
With $\mathbf{J}_R=\bm{\Sigma}_D^{-1}+\mathbf{H}_C^{\mathsf T}\mathbf{R}_C^{-1}\mathbf{H}_C\succ\0$, the stationarity condition $\nabla_{\mathbf{t}}J_{\rm aff}=2\mathbf{J}_R\mathbf{t}-2\mathbf{H}_C^{\mathsf T}\mathbf{R}_C^{-1}\mathbf{e}=\0$ gives the unique minimizer $\mathbf{t}^\star=\mathbf{J}_R^{-1}\mathbf{H}_C^{\mathsf T}\mathbf{R}_C^{-1}\mathbf{e}$. Substituting $\mathbf{t}^\star$ and applying the Woodbury identity yields
\begin{align}
J_{\rm aff}^\star
&=J_{D,\rm aff}^\star+\mathbf{e}^{\mathsf T}\!\left(\mathbf{R}_C^{-1}-\mathbf{R}_C^{-1}\mathbf{H}_C\mathbf{J}_R^{-1}\mathbf{H}_C^{\mathsf T}\mathbf{R}_C^{-1}\right)\mathbf{e}\nonumber\\
&=J_{D,\rm aff}^\star+\mathbf{e}^{\mathsf T}\!\left(\mathbf{R}_C+\mathbf{H}_C\bm{\Sigma}_D\mathbf{H}_C^{\mathsf T}\right)^{-1}\mathbf{e}.
\end{align}
Setting $\widehat{\bm{\zeta}}_F=(\mathbf{y}_C^\phi-\mathbf{c}-\mathbf{H}_C\widehat{\bm{\nu}}_D)/\lambda$ gives $\mathbf{e}=\lambda(\widehat{\bm{\zeta}}_F-\bm{\zeta})$, proving \eqref{eq:exact_profile_decomp} with covariance \eqref{eq:Sigma_branch}. Restricting $\bm{\zeta}\in\Z^{N_z}$ and comparing branches proves \eqref{eq:conditional_ils} and \eqref{eq:joint_ml_assoc}, whose exact optimality pertains to the affine family and leaves global nonlinear minimization as a separate problem.

\section*{Acknowledgment}
The authors used AI tools to assist with proofreading, language editing, the organization and rewriting of portions of the manuscript, and simulation code review. The authors reviewed and approved the resulting content and take full responsibility for this work.

\bibliographystyle{IEEEtran}
\bibliography{references}

\end{document}